\documentclass[aps,pra,10pt,superscriptaddress,twocolumn]{revtex4-2}
\usepackage{graphicx}
\usepackage{amsmath,amsthm,amssymb,dsfont}
\newtheorem{Theorem}{Theorem}

\newtheorem{Lemma}{Lemma}
\newtheorem{Definition}{Definition}
\newtheorem{Proposition}{Proposition}
\newtheorem{corollary}{Corollary}
\usepackage{mdframed}
\usepackage{orcidlink}
\usepackage{mathrsfs}
\newcommand{\ket}[1]{\left| #1 \right\rangle}
\newcommand{\bra}[1]{\left\langle #1 \right|}

\usepackage{hyperref}

\begin{document}

\title{Revealing Contextuality of Classically Simulable States and Its Connection to Nonlocality}

\author{Sumit Mukherjee}
\email{mukherjeesumit93@gmail.com}
\affiliation{Department of Astrophysics and High Energy Physics, S. N. Bose National Center for Basic Sciences, Block JD, Sector III, Salt Lake, Kolkata 700106, India}
\author{Archan S. Majumder}
\email{archan@bose.res.in}
\affiliation{Department of Astrophysics and High Energy Physics, S. N. Bose National Center for Basic Sciences, Block JD, Sector III, Salt Lake, Kolkata 700106, India}

\begin{abstract}
Can classically simulable quantum statistics conceal contextuality that would otherwise be revealed through access to additional degrees of freedom? We answer this question affirmatively by introducing the notion of \emph{extended contextuality} for quantum preparations, investigating its contextuality in higher-dimensional realizations involving pure states and ideal measurements. We first establish that any finite preparation-and-measurement scenario admits an extension involving pure states and projective measurements that preserves all original probabilities while simultaneously preserving the pairwise orthogonality relations among the preparations. Using this framework, we prove that every pairwise nonorthogonal ensemble of weakly antidistinguishable quantum states exhibits extended contextuality. Interestingly, our study reveals that even mutually commuting mixed-state ensembles, whose measurement statistics admit classical probabilistic descriptions, can possess such contextual extensions. We further construct ensembles whose states approach one another and the maximally mixed state with increasing dimension, while retaining extended contextuality. Moreover, using this we demonstrate quantum advantage in a suitably designed communication task using extended realizations of classically simulable mixed states. Finally, we establish that, in a bipartite scenario, full nonlocality implies extended contextuality of pairwise nonorthogonal steered preparations. Our results thus reveal a fundamental distinction between the classical simulability of operational statistics and the contextuality of their underlying quantum realizations.

\end{abstract}

\maketitle

\section{Introduction}

 Quantum contextuality is one of the most counterintuitive features of quantum theory, challenges our classical world view of physical reality, as epitomized by the seminal Kochen–Specker (KS) theorem \cite{KS67,Bell1966}. With its roots in Gleason's theorem \cite{Gleason1957}, it establishes that no assignment of predetermined, context-independent values to quantum observables can consistently preserve the functional relations among compatible observables. Beyond its foundational significance, KS contextuality has emerged as a resource for quantum information processing, with important applications in measurement-based quantum computation \cite{computationCon1,ComputationCon2,ComputationCon3}, magic-state quantum computation \cite{Howard2014,Raussendorf17}, quantum computational advantage and its relation to quasiprobability negativity \cite{Delfosse15,Raussendorfneg}, communication complexity and zero-error communication \cite{GuptaCon,Cubitt103}, and quantum randomness certification \cite{QRNGCon,Um2013}. These developments have motivated broader investigations into the nature of contextuality and its connections with other aspects of quantum theory (see ref. \cite{RMPContex} for details).

While the original KS theorem and its subsequent proofs \cite{CABELLO1996183,mermin90,Peres1990,Peres1991,Kernaghan1994,KernaghanPeres1995,Klyachko2008,YuOh2012,Lisonek2014} concern value assignments to projectors, a Positive-operator-valued-measure (POVM)-based extension of the KS argument was proposed for a single qubit. However, such proofs were subsequently questioned on the grounds that identical POVM elements appearing in different measurement contexts need not correspond to identical projectors in their higher-dimensional realizations \cite{Grudka}. Moreover, the conventional formulation of KS contextuality lacks theory independence. Subsequently, a theory-independent generalization of contextuality encompassing preparations, transformations, and generalized measurements was introduced \cite{Spekkens05}, based on operational equivalences among experimental procedures rather than on orthogonality structure of projectors.

Broadly, the proofs of Kochen--Specker (KS) contextuality can be classified into two categories, namely state-independent and state-dependent proofs. In the former, the incompatibility of quantum predictions with noncontextual value assignments is established irrespective of the underlying quantum state \cite{KS67,Peres1990,mermin90,Peres1991,CABELLO1996183,YuOh2012}, whereas in the latter, such incompatibility is revealed through the measurement statistics of suitably chosen quantum states \cite{Clifton93,Cabello_1995,Klyachko2008}. It is the latter that is particularly relevant to our present work, in which contextuality is investigated in relation to a given ensemble of quantum preparations.

Recently, motivated by state-dependent proofs of the KS theorem, a notion of contextuality of quantum states has been introduced \cite{Srikumar}, which is conceptually distinct from the earlier notion of preparation contextuality \cite{Spekkens05}. However, this notion of state-based contextuality is formulated for pure states, and its proofs rely on projective measurements. In practice, mixed states and POVMs can arise either from subjective ignorance about the underlying preparations and measurements or from restricted access to a larger quantum system involving auxiliary degrees of freedom or measurement apparatuses. This naturally raises the question of whether the notion of state-based contextuality can be generalized to encompass mixed states and generalized measurements.

In this work, we address this question by introducing the notion of \emph{extended contextuality} for quantum preparations. By employing state purification and Naimark dilation \cite{Busch2016,nielsenchuangbook}, we first establish that any finite prepare-and-measure scenario involving arbitrary pure or mixed quantum states and POVMs admits a realization in an enlarged Hilbert space involving only pure states and projective measurements, while exactly preserving the original probability table. We further show that these extensions can be constructed such that all pairwise orthogonality and nonorthogonality relations among the original preparations are simultaneously preserved. Building upon these results, we introduce the notion of extended contextuality through the contextuality of the associated pure-state ensemble and derive a sufficient condition for its manifestation. In particular, we prove that any weakly antidistinguishable ensemble of pairwise nonorthogonal quantum states admits an extended contextual realization, thereby linking state exclusion to contextual projective structures in an enlarged Hilbert space.

An important result that we establish through this new framework is that extended contextuality can arise even for quantum preparations whose original measurement statistics admit a completely classical description. We demonstrate this by constructing a family of mutually commuting mixed-state ensembles that are classically simulable for arbitrary POVMs, yet admit extended realizations exhibiting contextuality. This can be interpreted as indicating that, although the probability table generated by POVMs and an ensemble of mixed states admits a classical description, the extended probability table exhibits contextuality when all the degrees of freedom involved in the experiment are taken into account. Moreover, we show that the constituent states of these ensembles can become arbitrarily close to one another, and to the maximally mixed state, as the Hilbert-space dimension increases, while extended contextuality persists at every finite dimension. These results establish a distinction between classical simulability of the original operational statistics and contextuality of compatible quantum realizations, without implying that the original classical statistics themselves certify contextuality.

Finally, we explore an application of our framework to bipartite quantum correlations. Using the connection between full nonlocality \cite{Full_nonlocality12,Fullnonlocality24,FullCabello25,renner2026pureentangledstateslead} and antidistinguishability of steered preparations established by Renner et al. \cite{renner2026pureentangledstateslead}, we demonstrate that fully nonlocal bipartite correlations imply extended contextuality for the corresponding ensembles of steered states whenever the selected preparations are pairwise nonorthogonal. 

The remainder of this paper is organized as follows.In Sec. \ref{subsec:contstate}, we introduce the necessary definitions and preliminaries pertaining to the contextuality of states, followed by a discussion of antidistinguishability of states in Sec. \ref{subsec:antidistinguishability} and the notion of full nonlocality in Sec. \ref{subsec:fullnonlocality}.In Sec. \ref{subsec:contstate}, we formulate the framework of extended contextuality for quantum states, while in Sec. \ref{subsec:classicalSim}, we investigate the manifestation of extended contextuality in classically simulable mixed-state ensembles, including those comprising asymptotically indistinguishable preparations.In Sec. \ref{sec:bipartite}, we apply our framework to bipartite quantum correlations, establishing a connection between full nonlocality and the extended contextuality of steered preparations. Finally, in Sec. \ref{sec:discussion}, we discuss the physical significance and broader implications of our results.

\section{Prerequisites}\label{sec:prelim}
\subsection{Contextuality of a set of states}\label{subsec:contstate}

To define the notion of contextuality, we first consider a $d$-dimensional Hilbert space $\mathcal{H}$ and a set of operators $\{M_{i}\}$ acting on vectors in $\mathcal{H}$. A subset of these operators forms a \emph{context} if its elements are jointly measurable in the sense that they constitute a set of mutually commuting observables. Alternatively, a context can be defined in terms of a set of rank-one projectors $\{\pi_{k}\}_{k=1}^{d}$ on $\mathcal{H}$. Such a set of projectors forms a context if its elements are mutually orthogonal, i.e., $\pi_{k}\pi_{l}=0 \ \forall k\neq l$, and collectively constitute a complete projective measurement on $\mathcal{H}$, satisfying $\sum_{k}\pi_{k}=I_{\mathcal{H}}$. We denote by \textbf{$\Pi_{\mathcal{H}}$} the set of all projectors in $\mathcal{H}$ and $\mathcal{C}$ as the set all the contexts associated with $X$. A set of projectors $X \subseteq \Pi_{\mathcal{H}}$, together with an arbitrary set of contexts $C \subseteq \mathcal{C}$, each consisting exclusively of projectors from $X$, can be represented by a hypergraph $\mathscr{G}(X,C)$. The vertices of the hypergraph represent the projectors, while each hyperedge represents a context, connecting the vertices corresponding to the projectors that constitute that context \cite{Acin2015}. With this convenient tool in hand we can define a contextuality scenario as follows.

\begin{Definition}[Contextuality scenario]
A contextuality scenario is represented by a hypergraph
$\mathscr{G}(X,C)$, where $X$ is a finite set of rank-one
projectors acting on a Hilbert space $\mathcal{H}$, and
$C$ is a collection of contexts due to $X$. Each context
$C^{\star}\in\mathcal{C}$ is a complete set of mutually orthogonal
rank-one projectors satisfying
\begin{equation}
    \sum_{\pi_{k}\in C^{\star}}\pi_{k}=I_{\mathcal{H}},
    \qquad
    \pi_{k} \cdot \pi_{l}=0
    \quad \forall\,\pi_{k}\neq\pi_{l}\in C^{\star}.
\end{equation}
\end{Definition}
Now, a contextuality scenario represented by a given hypergraph may or may not exhibit contextuality. A contextuality scenario must satisfy certain criteria in order to exhibit contextuality.
\begin{Definition}
    A contextuality scenario given by the hypergraph $\mathscr{G}(X,C)$ is noncontextual if there exists value assignment $v: X \rightarrow \{0,1\}$ such that 
    \begin{equation}\label{eq:contextone}
        \sum_{ \pi_{k} \in C^{\star}} v(\pi_{k})=1,
    \end{equation}
   for all contexts $C^{\star} \in C$. If no such value assignment exists that simultaneously satisfies the conditions for all contexts, the scenario is said to exhibit contextuality.
\end{Definition}

A noncontextual value assignment can be viewed as a
consistent binary labelling (satisfying Eq.\eqref{eq:contextone}) of the vertices of a contextuality hypergraph, with exactly one vertex assigned the value
$1$ in every complete context. The absence of such an
assignment establishes state-independent KS contextuality.
Alternatively, fixing the value of a particular state
projector to $1$ may render an otherwise noncontextual
scenario inconsistent, leading to state-dependent
contextuality. This idea can be extended to a collection
of pairwise nonorthogonal pure states by assigning the
value $1$ to all their associated projectors and examining
whether the remaining projectors admit a consistent
assignment. In particular, orthogonality to any of these
states forces the corresponding projector to have the
value $0$, motivating the following definition of
implied projectors \cite{Srikumar}.

\begin{Definition}[Implied projectors]\label{def:impliedProj}
Let $\mathcal{S}=\{\ket{\psi_i}\bra{\psi_i}\}_{i=1}^{n}$
be a set of pairwise nonorthogonal pure states on a
Hilbert space $\mathcal{H}$. The set of projectors
implied by $\mathcal{S}$ is defined as
\begin{equation}
    \mathcal{I}(\mathcal{S})
    =
    \left\{
    \Pi\in\mathcal{P}_1(\mathcal{H})
    \,\middle|\,
    \exists\,i\in\{1,\ldots,n\}
    \text{ such that }
    \Pi\ket{\psi_i}=0
    \right\},
\end{equation}
where $\mathcal{P}_1(\mathcal{H})$ denotes the set of
all rank-one projectors on $\mathcal{H}$.
\end{Definition}
Now, a contextuality scenario $\mathscr{G}(X_{\mathcal{S}},
\mathcal{C}_{\mathcal{S}})$ is said to be implied by
a set of pairwise nonorthogonal pure states
$\mathcal{S}$ if we have the following
\begin{align}
    \mathcal{S}\subseteq X_{\mathcal{S}}, \ \ 
    X_{\mathcal{S}}\setminus\mathcal{S}
      \subseteq\mathcal{I}(\mathcal{S}), \ \ 
    \mathcal{C}_{\mathcal{S}}
      =\mathcal{C}(X_{\mathcal{S}}),
\end{align}
where $\mathcal{C}(X_{\mathcal{S}})$ denotes the
collection of all complete contexts formed by
projectors belonging to $X_{\mathcal{S}}$. Importantly, an implied contextuality scenario may or may not admit a consistent noncontextual value assignment to its constituent projectors. 
We define the contextuality of an implied scenario in terms of the existence of a consistent value assignment to its constituent projectors as:

\begin{Definition}[Contextual instance]\label{def:conInstance}
A set of pairwise nonorthogonal pure states
$\mathcal{S}=\{\ket{\psi_i}\bra{\psi_i}\}_{i=1}^{n}$
is said to form a contextual instance of an implied
contextuality scenario
$G(X_{\mathcal{S}},\mathcal{C}_{\mathcal{S}})$
if there exists no value assignment
$v:X_{\mathcal{S}}\rightarrow\{0,1\}$
satisfying simultaneously
\begin{align}
    &\sum_{\Pi\in C}v(\Pi)=1,
    &&\forall\,C\in\mathcal{C}_{\mathcal{S}},\\
    &v(\ket{\psi_i}\bra{\psi_i})=1,
    &&\forall\,i\in\{1,\ldots,n\}.
\end{align}
\end{Definition}
Finally, based on Definition \ref{def:conInstance}, we define the contextuality of a set of pure states, which will play an important role in establishing the framework of extended contextuality later in this paper.

\begin{Definition}[Contextuality of a set of pure states]\label{def:contextuality_pure}
A set of pairwise nonorthogonal pure states
$\mathcal{S}$ is said to be contextual if there
exists an implied contextuality scenario
$G(X_{\mathcal{S}},\mathcal{C}_{\mathcal{S}})$
for which $\mathcal{S}$ forms a contextual instance.
\end{Definition}
For an example, consider three pure states in $\mathcal H\simeq\mathbb C^3$,
\begin{equation}
\begin{aligned}
|\psi_1\rangle=\frac{|1\rangle+|2\rangle}{\sqrt{2}},
|\psi_2\rangle=\frac{|0\rangle+|2\rangle}{\sqrt{2}},
|\psi_3\rangle=\frac{|0\rangle+|1\rangle}{\sqrt{2}},
\end{aligned}
\label{eq:nine_ray_states}
\end{equation}
with the corresponding rank-one projectors
$P_i=|\psi_i\rangle\langle\psi_i|$. These states are
pairwise nonorthogonal, satisfying
$\langle\psi_i|\psi_j\rangle=1/2$ for all $i\neq j$. Now we introduce six additional rank-one projectors
$Q_i=|q_i\rangle\langle q_i|$ and
$R_i=|r_i\rangle\langle r_i|$, where
\begin{equation}
\begin{aligned}
|q_1\rangle&=|0\rangle,
&|r_1\rangle&=\frac{|1\rangle-|2\rangle}{\sqrt{2}},\\
|q_2\rangle&=|1\rangle,
&|r_2\rangle&=\frac{|0\rangle-|2\rangle}{\sqrt{2}},\\
|q_3\rangle&=|2\rangle,
&|r_3\rangle&=\frac{|0\rangle-|1\rangle}{\sqrt{2}}.
\end{aligned}
\label{eq:nine_ray_implied}
\end{equation}

\begin{figure}[t]
\centering
\begin{tikzpicture}[
    scale=0.65,
    every node/.style={font=\small},
    prep/.style={circle, draw=black, fill=red!40,
                 minimum size=8mm, inner sep=0pt},
    impA/.style={circle, draw=black, fill=blue!25,
                 minimum size=8mm, inner sep=0pt},
    impB/.style={circle, draw=black, fill=green!25,
                 minimum size=8mm, inner sep=0pt}
]

\node[impA] (Q1) at (-2.4,0.9) {$Q_1$};
\node[impA] (Q2) at ( 2.4,0.9) {$Q_2$};
\node[impA] (Q3) at ( 0,-3.0) {$Q_3$};

\node[prep] (P1) at (-4.2,2.8) {$P_1$};
\node[impB] (R1) at (-1.2,2.8) {$R_1$};

\node[prep] (P2) at (1.2,2.8) {$P_2$};
\node[impB] (R2) at (4.2,2.8) {$R_2$};

\node[prep] (P3) at (-1.8,-5.0) {$P_3$};
\node[impB] (R3) at (1.8,-5.0) {$R_3$};

\draw[blue!70!black, very thick]
    (Q1) -- (Q2) -- (Q3) -- (Q1);

\draw[red!75!black, very thick]
    (P1) -- (Q1) -- (R1) -- (P1);

\draw[green!55!black, very thick]
    (P2) -- (Q2) -- (R2) -- (P2);

\draw[violet!75!black, very thick]
    (P3) -- (Q3) -- (R3) -- (P3);

\node[blue!70!black] at (0,-0.25) {$C_0$};
\node[red!75!black] at (-2.7,2.1) {$C_1$};
\node[green!55!black] at (2.7,2.1) {$C_2$};
\node[violet!75!black] at (0,-4.2) {$C_3$};

\end{tikzpicture}
\caption{Orthogonality hypergraph of the nine-projector
contextuality scenario. The red vertices denote
preparation projectors $P_i \in \mathcal{S}$, the blue vertices denote
the projectors $Q_i \in \mathcal{I}(\mathcal{S})$, and the green vertices denote
the projectors $R_i \in \mathcal{I}(\mathcal{S})$. Each triangle represents a
complete rank-one projective context.}
\label{fig:nine_ray_graph}
\end{figure}
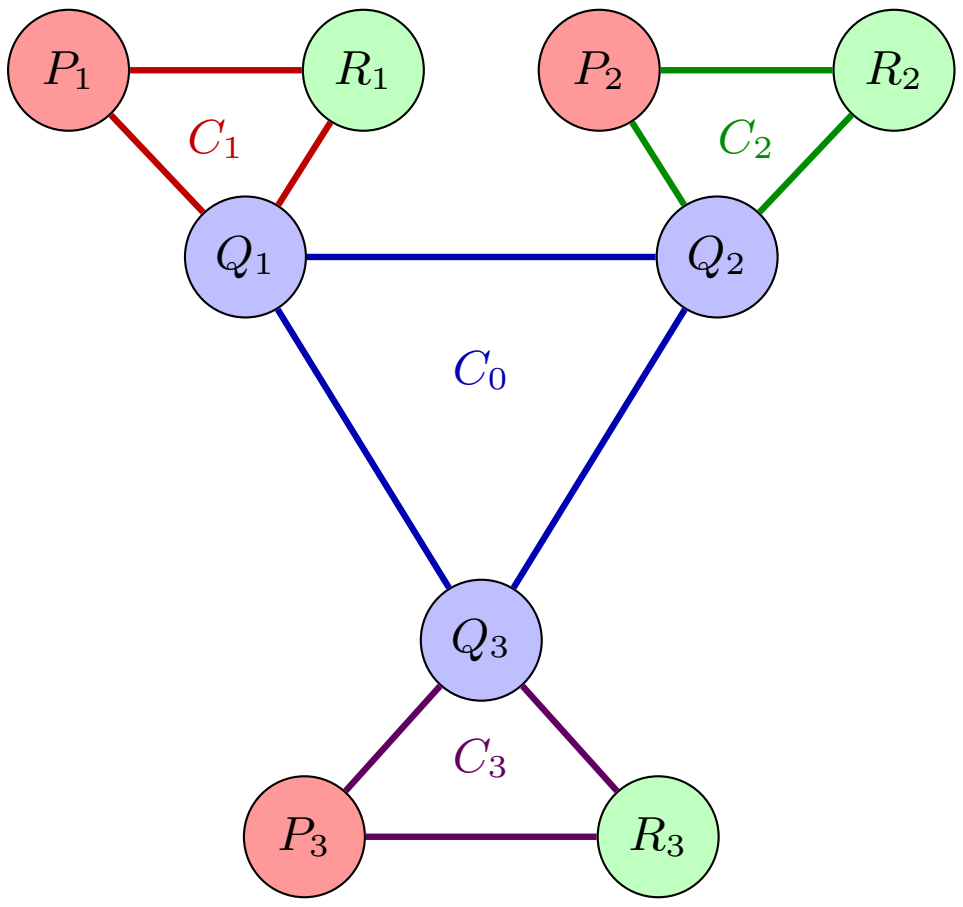

Since $\langle q_i|\psi_i\rangle
=\langle r_i|\psi_i\rangle=0$, we have
$Q_i,R_i\in\mathcal I(\mathcal S)$, where
$\mathcal S=\{P_1,P_2,P_3\}$. Therefore, the set
\begin{equation}
X_{\mathcal S}
=
\{P_i,Q_i,R_i\}_{i=1}^{3}
\label{eq:nine_ray_vertices}
\end{equation}
defines an implied contextuality scenario with
four complete rank-one projective contexts,
\begin{equation}
\begin{aligned}
C_0=\{Q_1,Q_2,Q_3\}, \ 
C_i=\{P_i,Q_i,R_i\},
\ i=1,2,3.
\end{aligned}
\label{eq:nine_ray_contexts}
\end{equation}
The corresponding orthogonality hypergraph is
illustrated in Fig.~\ref{fig:nine_ray_graph}.

Now, to establish contextuality, suppose that a
noncontextual value assignment exists satisfying
$v(P_i)=1$ for all $i=1,2,3$. Since each $C_i$
is a complete context, we must have
\begin{equation}
v(P_i)+v(Q_i)+v(R_i)=1.
\end{equation}
Consequently, $v(Q_i)=v(R_i)=0$ for every $i$.
However, the completeness of $C_0$ requires
\begin{equation}
v(Q_1)+v(Q_2)+v(Q_3)=1,
\end{equation}
whereas the preceding assignments give
$v(Q_1)+v(Q_2)+v(Q_3)=0$, leading to a
contradiction. Therefore, $\mathcal S$ forms a
contextual instance of the implied contextuality
scenario $G(X_{\mathcal S},\mathcal C_{\mathcal S})$.

\subsection{Antidistinguishability of quantum states}\label{subsec:antidistinguishability}

Antidistinguishability is a form of quantum state exclusion in
which a given measurement outcome allows one to conclusively rule out
a particular preparation, rather than identify the state that
was prepared (commonly known as state discrimination \cite{Helstrom1969}). Early investigations of state exclusion was appeared in its connection to the compatibility of quantum-state assignments
\cite{Caves2002}, and later played an important role in
the Pusey--Barrett--Rudolph theorem \cite{PBR2012}.
Conclusive state exclusion and the mathematical conditions
for antidistinguishability have been investigated in
Refs.~\cite{Bandyopadhyay2014,Heinosaari2018}. Among some recent developments \cite{conclusion1,conclusion2,conclusion3}, a connection between antidistinguishability and the contextuality of quantum-state ensembles has been established \cite{Srikumar}, which is particularly relevant to our present discussion.
\begin{Definition}[Antidistinguishability]
A finite set of quantum states
$\mathcal S=\{\rho_i\}_{i=1}^{n}$ is said to be
antidistinguishable if there exists an $n$-outcome POVM
$\mathcal M=\{E_i\}_{i=1}^{n}$, satisfying
$E_i\geq 0$ and $\sum_{i=1}^{n}E_i=I_{\mathcal H}$,
such that
\begin{equation}
\operatorname{Tr}(E_i\rho_i)=0,
\qquad \forall i\in\{1,\ldots,n\}.
\end{equation}
\end{Definition}

A weaker form of antidistinguishability allows each
measurement outcome to exclude at least one preparation,
without requiring a one-to-one correspondence between
the outcomes and the states.

\begin{Definition}[Weak antidistinguishability]
\label{def:weakAnti}
A set of quantum states
$\mathcal{S}=\{\rho_i\}_{i=1}^{n}$ is said to be
weakly antidistinguishable by a POVM
$\mathcal{M}=\{E_j\}_{j=1}^{m}$ if, for every
measurement outcome $j$, there exists at least
one state $\rho_i\in\mathcal{S}$ such that
\begin{equation}
    \operatorname{Tr}(E_j\rho_i)=0,
    \qquad \forall\,j\in\{1,\ldots,m\}.
\end{equation}
\end{Definition}

Clearly, antidistinguishability implies weak
antidistinguishability, although the converse
does not hold in general. This particular type of state exclusion will be used as an important tool to establish our main results.

\subsection{Full nonlocality of bipartite quantum correlations}\label{subsec:fullnonlocality}
Bell nonlocality refers to correlations between spatially separated parties that cannot be reproduced by a local hidden-variable model. However, the violation of local realism does not necessarily imply that the correlations are entirely devoid of a local contribution. In fact, certain Bell-nonlocal correlations can be expressed as convex combinations of local and nonlocal correlations. This motivates the stronger notion of \textit{full nonlocality} \cite{Full_nonlocality12,Fullnonlocality24,FullCabello25,renner2026pureentangledstateslead}, which characterizes correlations admitting no nonzero local contribution.

Consider a bipartite Bell scenario in which Alice and Bob choose measurement settings $x$ and $y$, respectively, and obtain outcomes $a$ and $b$. Their joint correlations are described by the conditional probability distribution $p(a,b|x,y)$. Following the Elitzur--Popescu--Rohrlich (EPR) decomposition \cite{ELITZUR199225}, we may write
\begin{equation}
p(a,b|x,y)
=
q_L p_L(a,b|x,y)
+
(1-q_L)p_{NS}(a,b|x,y),
\end{equation}
where $0\leq q_L\leq 1$, $p_L(a,b|x,y)$ denotes a local correlation admitting a local hidden-variable model, and $p_{NS}(a,b|x,y)$ is an arbitrary nonsignaling correlation.

The \textit{local content} of $p$ is defined as the maximum weight of the local contribution over all such decompositions:
\begin{equation}
\mathrm{LC}(p)
=
\max\left\{
q_L:
p=q_Lp_L+(1-q_L)p_{NS}
\right\}.
\end{equation}

\begin{Definition}[Full nonlocality]\label{def: fullNon}
A bipartite correlation $p(a,b|x,y)$ is said to exhibit \textit{full nonlocality} if its local content vanishes, namely, $\mathrm{LC}(p)=0$.
\end{Definition}

Thus, a fully nonlocal correlation cannot contain any positive fraction of correlations admitting a local hidden-variable description, even when the remaining component is allowed to be an arbitrary nonsignaling correlation. Full nonlocality is therefore strictly stronger than ordinary Bell nonlocality.

\section{Results}

\subsection{Contextuality of extended states}\label{subsec:extStates}

\begin{Proposition} \label{prop:pure_projective}
Let $\mathcal{H}$ be a finite-dimensional Hilbert space, and let $\mathcal{S}=\{\rho_x\}_{x=1}^{N}$
be a finite set of quantum states on $\mathcal{H}$, where the $\rho_x$ may be pure or mixed. Let $\mathsf{M}=\{E_a\}_{a=1}^{m}$
be an $m$-outcome POVM on $\mathcal{H}$, so that $
E_a\geq 0, \sum_{a=1}^{m}E_a=I_{\mathcal{H}}$.
The experiment generates the probabilities $ p(a|x)=\operatorname{Tr}(\rho_xE_a)$. Then there exists a finite-dimensional Hilbert space $\mathcal{K}$, a set of $N$ pure states $
\tilde{\mathcal{S}}=\{|\Phi_x\rangle\langle\Phi_x|\}_{x=1}^{N} $
on $\mathcal{K}$, and an $m$-outcome projective measurement
$ \mathsf{P}=\{\Pi_a\}_{a=1}^{m} $
on $\mathcal{K}$, such that 
\begin{equation}
   \langle\Phi_x|\Pi_a|\Phi_x\rangle =\operatorname{Tr}(\rho_xE_a)
\end{equation}
for every $x=1,\ldots,N$ and every $a=1,\ldots,m$. Hence, the complete probability table of the original experiment is exactly
invariant under the extension: $p'(a|x)=p(a|x) \ \forall\,x,a.$
\end{Proposition}

\begin{proof}
To prove the proposition we proceed in two explicit stages. First, we show how to purify every state in the set $\mathcal{S}$ in a common enlarged Hilbert space and then we show those pure states can be embedded in a even larger dimensional Hilbert space where the POVM $\mathsf{M}=\{E_a\}_{a=1}^{m}$ has a Neimark extension to projectors such that the probabilities of outcomes remains unaltered.For the purification part, without loss of generality, let us take the dimension of the initial system-state Hilbert space $\mathcal{H}$ to be equal to that of the auxiliary Hilbert space $\mathcal{H}_R$, i.e., $\dim\mathcal{H}=\dim\mathcal{H}_R=d$.

Now, every state $\rho_x$ can in general be represented as,
\begin{equation}
  \rho_x
=
\sum_{j=1}^{d}
\lambda_j^{(x)}
|e_j^{(x)}\rangle\langle e_j^{(x)}|,  
\end{equation}
where $\lambda_j^{(x)}\geq 0$, $\sum_j\lambda_j^{(x)}=1$, and $|e_j^{(x)}\rangle$ are arbitrary basis vectors.

If an orthonormal basis of $\mathcal{H}_R$, is represented by the basis vectors $\{|j\rangle_R\}_{j=1}^{d}$ then we can write,
\begin{equation}
\label{eq:pure_R}
|\psi_x\rangle
=\sum_{j=1}^{d}
\sqrt{\lambda_j^{(x)}}
\,|e_j^{(x)}\rangle\otimes|j\rangle_R.    
\end{equation}

It is easy to see that the state represented by Eq. \eqref{eq:pure_R} is a normalized pure state as
\begin{align}
\langle\psi_x|\psi_x\rangle
&=
\sum_{j,k}
\sqrt{\lambda_j^{(x)}\lambda_k^{(x)}}
\langle e_k^{(x)}|e_j^{(x)}\rangle
\langle k|j\rangle
\nonumber\\
&=
\sum_j\lambda_j^{(x)} =1.
\end{align}

Furthermore, we have,
\begin{equation}
\operatorname{Tr}_R
\left(
|\psi_x\rangle\langle\psi_x|
\right)
= \rho_x.   
\end{equation}
Then, on the enlarged space $
\mathcal{H}_0 := \mathcal{H}\otimes\mathcal{H}_R,$ we can define $
F_a:=E_a\otimes I_R$ as the enlarged version of the POVM element $E_{a}$, $\forall E_{a} \in M $. Clearly, These operators are also POVM because as $F_a\geq 0$ if $E_{a}\geq 0$, and
\begin{align}
\sum_aF_a
&=
\left(\sum_aE_a\right)\otimes I_R
\nonumber\\
&=
I_{\mathcal{H}}\otimes I_R
\nonumber\\
&=
I_{\mathcal{H}_0}.
\end{align}

Moreover, for every $x,a$,
\begin{align}
\langle\psi_x|F_a|\psi_x\rangle
&=
\langle\psi_x|
(E_a\otimes I_R)
|\psi_x\rangle
\nonumber\\
&=
\operatorname{Tr}
\left[
E_a\operatorname{Tr}_R \left(
|\psi_x\rangle\langle\psi_x|\right)\right]
\nonumber\\
&=\operatorname{Tr}(E_a\rho_x)
\nonumber\\
&=\operatorname{Tr}(\rho_xE_a).
\end{align}

Thus, purification has not changed any of the original probabilities.
We now have pure states, but the measurements $F_a$ are still general
POVM effects. In order to map the POVM to a PVM, let us introduce another auxiliary Hilbert space $\mathcal{H}_A\simeq\mathbb{C}^{m}$ with orthonormal basis $\{|a\rangle_A\}_{a=1}^{m}$, such that the final Hilbert space becomes $\mathcal{K}=\mathcal{H}_0\otimes\mathcal{H}_A=\mathcal{H}\otimes\mathcal{H}_R\otimes\mathcal{H}_A$.

Now we can define a map $ V:\mathcal{H}_0\longrightarrow\mathcal{K}$ represented as
\begin{equation}
V|\varphi\rangle=\sum_{a=1}^{m}\sqrt{F_a}\,|\varphi\rangle\otimes|a\rangle_A. 
\end{equation}

It's easy to see that $V$ is an isometry. For instance, for arbitrary two arbitrary states $|\varphi\rangle,|\chi\rangle\in\mathcal{H}_0$,
\begin{align}
\langle V\chi|V\varphi\rangle
&=
\sum_{a,b}
\langle\chi|
\sqrt{F_b}\sqrt{F_a}
|\varphi\rangle
\langle b|a\rangle
\nonumber\\
&=
\sum_a
\langle\chi|F_a|\varphi\rangle
\nonumber\\
&=
\langle\chi|
\left(\sum_aF_a\right)
|\varphi\rangle
\nonumber\\
&=
\langle\chi|\varphi\rangle.
\end{align}

Therefore, $V^\dagger V=I_{\mathcal{H}_0}$. Hence, $V$ preserves norms and inner products.
Now for each original preparation $x$, we define $|\Phi_x\rangle:=V|\psi_x\rangle$, and since $V$ is an isometry,
\begin{align}
\langle\Phi_x|\Phi_x\rangle
&=
\langle\psi_x|V^\dagger V|\psi_x\rangle =1.
\end{align}

Thus, each $|\Phi_x\rangle$ is a normalized pure state in $\mathcal{K}$.
Moreover, there is exactly one $|\Phi_x\rangle$ corresponding to every
original $\rho_x$. Hence, the number of preparations is unchanged, i.e., $|\mathcal{S}'|=|\mathcal{S}|=N$.

Now, in the extended Hilbert space $\mathcal{K}$ a projector can be defined as,
\begin{equation}
  \Pi_a=I_{\mathcal{H}_0}\otimes|a\rangle\langle a|_A.  
\end{equation}

Each $\Pi_a$ is a projector because $ \Pi_a^2=I_{\mathcal{H}_0}\otimes\left(|a\rangle\langle a|\right)^2=
\Pi_a$, and $\Pi_a^\dagger=\Pi_a$. Moreover, for $a\neq b$,
$\Pi_a\Pi_b = I_{\mathcal{H}_0} \otimes |a\rangle\langle a|b\rangle\langle b|=0$, since $\langle a|b\rangle=0$.
Finally we also have,
\begin{align}
\sum_{a=1}^{m}\Pi_a
&=
I_{\mathcal{H}_0}
\otimes
\sum_a|a\rangle\langle a|=
I_{\mathcal{K}}.
\end{align}

Therefore, $\{\Pi_a\}_{a=1}^{m}$ is an $m$-outcome PVM. It now remains to show that such an extension of reproduces the original probabilities.
From the definition of $V$,
\[
V|\psi_x\rangle
=
\sum_b
\sqrt{F_b}|\psi_x\rangle\otimes|b\rangle_A.
\]

Applying $\Pi_a$ from right side, we obtain
\begin{align}
\Pi_aV|\psi_x\rangle
&=
\left(
I\otimes|a\rangle\langle a|
\right)
\sum_b
\sqrt{F_b}|\psi_x\rangle\otimes|b\rangle
\nonumber\\
&=
\sqrt{F_a}|\psi_x\rangle\otimes|a\rangle.
\end{align}

Hence,
\begin{align}
\langle\Phi_x|\Pi_a|\Phi_x\rangle
&=
\|\Pi_a|\Phi_x\rangle\|^2
\nonumber\\
&=
\|\sqrt{F_a}|\psi_x\rangle\|^2
\nonumber\\
&=
\langle\psi_x|F_a|\psi_x\rangle
\nonumber\\
&=
\langle\psi_x|
(E_a\otimes I_R)
|\psi_x\rangle
\nonumber\\
&=
\operatorname{Tr}(\rho_xE_a).
\end{align}

Therefore,
\begin{equation}
\langle\Phi_x|\Pi_a|\Phi_x\rangle
=
\operatorname{Tr}(\rho_xE_a)
\qquad
\forall\,x,a.    
\end{equation}

Thus, every probability in the original experiment is exactly reproduced
by the pure-state and projective-measurement realization in the enlarged
Hilbert space.
\end{proof}

\begin{corollary}
If the original experiment contains a zero-probability relation, i.e.,
$\operatorname{Tr}(\rho_xE_a)=0$, then the corresponding pure-state and projective-measurement realization satisfies
\begin{equation}
\langle\Phi_x|\Pi_a|\Phi_x\rangle=0.    
\end{equation}
More generally, every probability, including every nonzero probability
and its numerical value, is exactly preserved under the construction.
\end{corollary}
Note that, although the purification defined in Eq. \eqref{eq:pure_R} and its subsequent purification to $\ket{\Phi_{x}}$ is sufficient for preserving the preparation-and-measurement statistics, a particular choice of common purifications will be considered in Proposition \ref{prop:support} to ensure simultaneous preservation of the pairwise nonorthogonality relations among the original states.

In order to define the extended contextuality for states let us first consider the extended scenario $(\tilde{\mathcal{S}},\tilde{\mathcal{M}})$ of an arbitrary scenario $(\mathcal{S},\mathcal{M})$, with $\mathcal{S}=\{\rho_i\}_{i=1}^{n}$ and $\mathcal{M}=\{E_j\}_{j=1}^{m}$, is constructed by first purifying all the states $\rho_i\in\mathcal{S}$ and subsequently embedding the resulting pure states into an extended Hilbert space $\mathcal{K}$, thereby obtaining the set $\tilde{\mathcal{S}}=\{\ket{\psi_i}\bra{\psi_i}\}_{i=1}^{n}$ of pure states $\ket{\psi_i}\in\mathcal{K}$. In the same Hilbert space $\mathcal{K}$, the POVM $\mathcal{M}=\{E_j\}_{j=1}^{m}$ is extended, through a Naimark dilation, to the PVM $\tilde{\mathcal{M}}=\{\Pi_i\}_{i=1}^{m}$, where each $\Pi_i$ is a projector on $\mathcal{K}$ such that the probabilities remain invariant under the extension, i.e., $
p(i,j)=\operatorname{Tr}[E_j\rho_i]
=\operatorname{Tr}[\ket{\psi_i}\bra{\psi_i}\Pi_j],
 \forall, i,j$. Thus, $\tilde{\mathcal{S}},\tilde{\mathcal{M}}\subset\mathcal{L}(\mathcal{K})$, while $\mathcal{S},\mathcal{M}\subset\mathcal{L}(\mathcal{H})$, where $\mathcal{L}(\mathcal{R})$ denotes the set of all linear operators acting on the Hilbert space $\mathcal{R}$.

\begin{Definition}[Extended contextuality]\label{def:extendedCon}
 A  set of states $\mathcal{S}$ is extended contextual if there exists a extended scenario $(\tilde{\mathcal{S}},\tilde{\mathcal{M}})$ of $(\mathcal{S},\mathcal{M})$ in which $\tilde{\mathcal{S}}$ is a contextual instance.
\end{Definition}
Note that this notion of extended contextuality differs from that discussed in \cite{amaralExt}. A crucial step in constructing an extended contextuality scenario is to establish a procedure for extending a set of mixed states to pure states in a larger Hilbert space while preserving all pairwise orthogonality and nonorthogonality relations among the original states. This preservation is essential for ensuring that the notion of contextuality of the extended pure-state ensemble is well defined. To this end, we establish the following results.
\begin{Proposition}[Preservation of nonorthogonality of states under extensions]\label{prop:support}
Let $\mathcal{S}=\{\rho_x\}_{x=1}^{N}$ be a finite set of quantum states on a finite-dimensional Hilbert space $\mathcal{H}$. Suppose that two states $\rho_x$ and $\rho_y$ are regarded as orthogonal precisely when their supports are orthogonal, equivalently, $\operatorname{Tr}(\rho_x\rho_y)=0$.
Then there exists a single common enlarged Hilbert space and a set of pure states $ \{|\Phi_x\rangle\}_{x=1}^{N} $
such that, simultaneously for every pair $x,y$ the following implications hold,
\begin{equation}
    \operatorname{Tr}(\rho_x\rho_y)=0
    \quad\Longleftrightarrow\quad
    \langle\Phi_x|\Phi_y\rangle=0.
\end{equation}

Consequently, if the original collection $\{\rho_x\}$ is pairwise nonorthogonal, then the entire collection of pure states $\{|\Phi_x\rangle\}$ can be chosen to be pairwise nonorthogonal simultaneously.
\end{Proposition}

\begin{proof}
Let $d=\dim\mathcal{H}$, and $ \{|j\rangle\}_{j=1}^{d}$ be an orthonormal basis of $\mathcal{H}$. As in the previous case , let us introduce an auxiliary Hilbert space $\mathcal{H}_R$ of the same dimension, with corresponding orthonormal basis $\{|j\rangle_R\}_{j=1}^{d}$. Moreover, we define a unnormalized maximally entangled state as
\begin{equation}
\label{eq:maxentangled}
    |\Omega\rangle
    =
    \sum_{j=1}^{d}|j\rangle\otimes|j\rangle_R.
\end{equation}

Now, for every state $\rho_x$, its purification can be defined using the same reference vector and the same ancillary Hilbert space space as,
\begin{equation}\label{eq:purificationRule}
    |\psi_x\rangle
    =
    (\sqrt{\rho_x}\otimes I_R)|\Omega\rangle.
\end{equation}

Thus, we do not choose an arbitrary purification separately for each state. Every state is purified according to the same prescription. We then have
\begin{align}
    \langle\psi_x|\psi_x\rangle
    &=\langle\Omega|
    (\rho_x\otimes I_R)
    |\Omega\rangle = \operatorname{Tr}(\rho_x)=1.
\end{align}

Furthermore, on marginalization we get $ \operatorname{Tr}_R \left( |\psi_x\rangle\langle\psi_x| \right)=\rho_x$. Thus, $|\psi_x\rangle$ is indeed a purification of $\rho_x$. Now consider two quantum states $\rho_x$ and $\rho_y$ such that their corresponding pure-state overlap is
\begin{align}
\label{eq:eqoverlap}
    \langle\psi_x|\psi_y\rangle
    &=
    \langle\Omega|
    (\sqrt{\rho_x}\sqrt{\rho_y}\otimes I_R)
    |\Omega\rangle
    \nonumber\\
    &=
    \operatorname{Tr}
    \left(
    \sqrt{\rho_x}\sqrt{\rho_y}
    \right).
\end{align}

We now establish explicitly the relation between the vanishing of this quantity and orthogonality of the supports.

\medskip
\noindent
\begin{Lemma}\label{lem:trace}
For any two positive semidefinite operators $A$ and $B$ on a finite-dimensional Hilbert space,
\begin{equation}
    \operatorname{Tr}(AB)=0
    \quad\Longleftrightarrow\quad
    \operatorname{supp}(A)\perp\operatorname{supp}(B).
\end{equation}    
\end{Lemma}

\medskip
\noindent
\textit{Proof.}
Since $A$ and $B$ are positive semidefinite operators, we can write
\begin{align}
    \operatorname{Tr}(AB)
    &=
    \operatorname{Tr}
    \left(
    A^{1/2}BA^{1/2}
    \right)
    \nonumber\\
    &=
    \operatorname{Tr}
    \left[
    \left(
    B^{1/2}A^{1/2}
    \right)^{\dagger}
    \left(
    B^{1/2}A^{1/2}
    \right)
    \right]
    \nonumber\\
    &=
    \left\|
    B^{1/2}A^{1/2}
    \right\|_{\mathrm{HS}}^{2}
    \geq 0,
\end{align}
where $\|\cdot\|_{\mathrm{HS}}$ denotes the Hilbert--Schmidt norm.

Therefore, $\operatorname{Tr}(AB)=0$ holds if and only if $ B^{1/2}A^{1/2}=0$. Similarly, taking the adjoint we also get $ A^{1/2}B^{1/2}=0$.
Now, its evident that $ \operatorname{supp}(A^{1/2})=\operatorname{supp}(A)$, and, $ \operatorname{supp}(B^{1/2}) = \operatorname{supp}(B)$. Moreover, the relation $B^{1/2}A^{1/2}=0$
implies
\begin{equation}
    \operatorname{Ran}(A^{1/2})
    \subseteq
    \ker(B^{1/2}).
\end{equation}

Further, we know that for a positive semidefinite operator, $\ker(B^{1/2}) = \operatorname{supp}(B)^{\perp}$. Now, since $\operatorname{Ran}(A^{1/2})=\operatorname{supp}(A)$ in finite dimension, it follows that,
\begin{equation}
    \operatorname{supp}(A)
    \subseteq
    \operatorname{supp}(B)^{\perp}.
\end{equation}

Hence, we finally have
\begin{equation}
    \operatorname{supp}(A)
    \perp
    \operatorname{supp}(B).
\end{equation}

Conversely, if $\operatorname{supp}(A) \perp \operatorname{supp}(B)$, then the range of $A$ lies in the kernel of $B$, so that $BA=0$, and consequently
\begin{equation}
    \operatorname{Tr}(AB)=0.
\end{equation}
This proves the lemma.

\medskip

We now apply the Lemma \ref{lem:trace} to the operators $\sqrt{\rho_x}$ and $\sqrt{\rho_y}$. Since both are positive semidefinite, $\operatorname{Tr}\left(\sqrt{\rho_x}\sqrt{\rho_y}\right)=0$ if and only if
\begin{equation}
    \operatorname{supp}(\sqrt{\rho_x})
    \perp
    \operatorname{supp}(\sqrt{\rho_y}).
\end{equation}

Again, since taking the positive square root of a positive semidefinite operator does not change its support, we have $
    \operatorname{supp}(\sqrt{\rho_x}) = \operatorname{supp}(\rho_x)$, and, $\operatorname{supp}(\sqrt{\rho_y})
    =\operatorname{supp}(\rho_y)$. Consequently we have, $\operatorname{Tr}\left(\sqrt{\rho_x}\sqrt{\rho_y} \right)=0
    $ if and only if $\quad \operatorname{supp}(\rho_x) \perp \operatorname{supp}(\rho_y)$. Further, applying Lemma \ref{lem:trace} directly to $\rho_x$ and $\rho_y$ readily gives $\operatorname{supp}(\rho_x) \perp \operatorname{supp}(\rho_y)$ $\quad \operatorname{Tr}(\rho_x\rho_y)=0$.

Combining these relations with Eq. \eqref{eq:eqoverlap} we obtain
\begin{equation}
    \langle\psi_x|\psi_y\rangle=0
    \quad\Longleftrightarrow\quad
    \operatorname{Tr}(\rho_x\rho_y)=0.
\end{equation}

Or equivalently we may write,
\begin{equation}
    \operatorname{Tr}(\rho_x\rho_y)>0
    \quad\Longleftrightarrow\quad
    \langle\psi_x|\psi_y\rangle>0.
\end{equation}

This holds for every pair $x,y$ simultaneously, because all the purifications were constructed using the same rule given by Eq. \eqref{eq:purificationRule}.
Therefore, if the original set is pairwise nonorthogonal, i.e., $\operatorname{Tr}(\rho_x\rho_y)>0$ then $\langle\psi_x|\psi_y\rangle>0$. Thus, the entire purified set is pairwise nonorthogonal.

Finally, we argue that turning the POVM into a PVM does not destroy this property. To see this, recall that $V$ be the Naimark isometry such that $|\Phi_x\rangle=V|\psi_x\rangle$. Since $V$ is an isometry, $V^{\dagger}V=I$.

Therefore, for every pair $x,y$,
\begin{align}
    \langle\Phi_x|\Phi_y\rangle
    &=
    \langle\psi_x|V^{\dagger}V|\psi_y\rangle
    \nonumber\\
    &=
    \langle\psi_x|\psi_y\rangle.
\end{align}

Hence,
\begin{equation}
    \langle\Phi_x|\Phi_y\rangle
    =
    \operatorname{Tr}
    \left(
    \sqrt{\rho_x}\sqrt{\rho_y}
    \right).
\end{equation}

Thus, the Naimark extension preserves the inner products of the chosen purifications exactly. In particular,
\begin{equation}\label{eq:zeroNon}
    \operatorname{Tr}(\rho_x\rho_y)>0
    \quad\Longleftrightarrow\quad
    \langle\Phi_x|\Phi_y\rangle\neq 0.
\end{equation}

Therefore, all originally nonorthogonal pairs remain nonorthogonal simultaneously in the final pure-state and PVM realization.
\end{proof}

We have now set the stage to prove the main result of this paper which is discussed in the following.

\begin{Theorem}[Sufficient condition for extended contextuality]
\label{thm:sufficient_contextuality}
Let $ \mathcal S=\{\rho_i\}_{i=1}^{n}$
be a finite set of density operators on $\mathcal H$, not necessarily pure, satisfying
$\operatorname{Tr}(\rho_i\rho_j)>0$, $\forall i\neq j$. Let this set of states is weakly antidistinguishable. Then the preparation ensemble $\mathcal S$ exhibits extended contextuality in the sense of Definition \ref{def:contextuality_pure}. More precisely, there exists a probability-preserving extended scenario $(\tilde{\mathcal S},\tilde{\mathcal M})$ in which $\tilde{\mathcal S}$ is a pairwise nonorthogonal set of pure states that forms a contextual instance of a finite implied contextuality scenario.
\end{Theorem}

\begin{proof}
To prove this, we construct an extended realization of $(\mathcal S,\mathcal M)$ and show that the corresponding pure-state preparations do not admit a noncontextual value assignment in a suitable contextuality scenario induced by this extension.

By Proposition \ref{prop:pure_projective}, there exists a finite-dimensional Hilbert space $\mathcal K$, a set of pure states $\tilde{\mathcal S}= \{P_i=|\Phi_i\rangle\langle\Phi_i|\}_{i=1}^{n}$,
and a PVM $
\tilde{\mathcal M}
=
\{\Pi_a\}_{a=1}^{m}$,
such that
\begin{equation}
\operatorname{Tr}(\rho_iE_a)
=
\langle\Phi_i|\Pi_a|\Phi_i\rangle,
\qquad\forall i,a.
\end{equation}

We choose the common canonical purifications of Proposition \ref{prop:support}, followed by the Naimark isometry of Proposition \ref{prop:pure_projective}. This ensures that the same extension preserves both the probability table and the pairwise nonorthogonality relations of the states.

Indeed, it follows from Eq. \eqref{eq:zeroNon} of Proposition \ref{prop:support} that the extensions of two nonorthogonal states $\rho_i$ and $\rho_j$ must satisfy $
\langle\Phi_i|\Phi_j\rangle\neq0,
\ \forall i\neq j$.

Thus, $\tilde{\mathcal S}$ is a pairwise nonorthogonal set of pure states. Since the set of states is weakly antidistinguishable, there exists an $m$-outcome POVM $\mathcal M=\{E_a\}_{a=1}^{m}$ such that $E_a\geq0$ and $\sum_{a=1}^{m}E_a=I_{\mathcal H}$, and for every measurement outcome $a$, there exists at least one state $\rho_{i(a)}\in\mathcal S$ satisfying $\operatorname{Tr}\left(E_a\rho_{i(a)}\right)=0$. Then combining the state exclusion condition with the probability-preservation relation of Proposition \ref{prop:pure_projective}, we obtain
\begin{equation}
\langle\Phi_{i(a)}|\Pi_a|\Phi_{i(a)}\rangle=0,
\qquad\forall a.
\end{equation}

Moreover, since $\Pi_a$ is an orthogonal projector, $
\langle\Phi_{i(a)}|\Pi_a|\Phi_{i(a)}\rangle=\|\Pi_a|\Phi_{i(a)}\rangle\|^2$. Hence, 
\begin{equation}\label{eq:zeroProj}
  \Pi_a|\Phi_{i(a)}\rangle=0,
\forall a.  
\end{equation}

Now, each projector $\Pi_a$ can be decomposed into mutually orthogonal rank-one projectors $\Pi_a=\sum_{k=1}^{r_a}\pi_{ak}$,
where $r_a=\operatorname{rank}(\Pi_a)$. Because $\tilde{\mathcal M}$ is a PVM, these rank-one projectors collectively satisfy $
\sum_{a=1}^{m}\sum_{k=1}^{r_a}
\pi_{ak}
=
I_{\mathcal K}$,
and are mutually orthogonal. Therefore,
\begin{equation}
C_0
=
\{\pi_{ak}:1\leq a\leq m,\,
1\leq k\leq r_a\}
\end{equation}
is a complete rank-one projective context on $\mathcal K$. Now, from Eq. \eqref{eq:zeroProj} we have,
\begin{equation}
0=\Pi_a|\Phi_{i(a)}\rangle
=
\sum_{k=1}^{r_a}\pi_{ak}|\Phi_{i(a)}\rangle.
\end{equation}

To establish the corresponding relation for every individual rank-one projector, observe that
\begin{align}\label{eq:sumZero}
0
&=
\langle\Phi_{i(a)}|\Pi_a|\Phi_{i(a)}\rangle=
\sum_{k=1}^{r_a}
\|\pi_{ak}|\Phi_{i(a)}\rangle\|^2.
\end{align}

Now, since every term in the sum in Eq. \eqref{eq:sumZero} is nonnegative, each term must vanish, yielding $
\pi_{ak}|\Phi_{i(a)}\rangle=0, \ \forall a,k$, or equivalently, $
P_{i(a)}\pi_{ak}=0, \ \forall a,k$. Thus, every projector belonging to the complete context $C_0$ is orthogonal to at least one of the pure-state preparation projectors.

Since for each projector $\pi_{ak}\in C_0$, the rank-one projectors $P_{i(a)}$ and $\pi_{ak}$ are mutually orthogonal, their one-dimensional ranges are spanned by two orthonormal vectors. By completing these vectors to an orthonormal basis of $\mathcal K$, we can construct a complete rank-one projective context $C_{ak}$ containing both projectors. In particular,
\begin{equation}
\label{eq:extraContext}
P_{i(a)},\pi_{ak}\in C_{ak},
\qquad
\sum_{Q\in C_{ak}}Q=I_{\mathcal K}.
\end{equation}

Now, consider any $
Q\in C_{ak}\setminus\{P_{i(a)}\}$. Since the projectors forming $C_{ak}$ are mutually orthogonal, $ QP_{i(a)}=0$. Then, using $P_{i(a)}=|\Phi_{i(a)}\rangle\langle\Phi_{i(a)}|$, we obtain $
Q|\Phi_{i(a)}\rangle=0$. By Definition \ref{def:impliedProj}, this implies $
Q\in\mathcal I(\tilde{\mathcal S})$. This establishes that every additional projector required to complete $C_{ak}$ is an implied projector of $\tilde{\mathcal S}$.

Now we define set of all distinct projectors
\begin{equation}
X_{\tilde{\mathcal S}}
=
\tilde{\mathcal S}
\cup C_0
\cup
\bigcup_{a,k}C_{ak},
\end{equation}
where $\tilde{\mathcal S}$ is identified with its rank-one projectors $P_i$. This set is finite because the number of states, measurement outcomes, and projectors in each context is finite. Now, by construction, $
\tilde{\mathcal S}\subseteq X_{\tilde{\mathcal S}}$,
and, $
X_{\tilde{\mathcal S}}\setminus\tilde{\mathcal S}
\subseteq
\mathcal I(\tilde{\mathcal S})$. Let $
\mathcal C_{\tilde{\mathcal S}}
=
\mathcal C(X_{\tilde{\mathcal S}})$
denote the collection of all complete rank-one projective contexts formed by projectors belonging to $X_{\tilde{\mathcal S}}$. These relations satisfies all the conditions of Definition 4. Therefore, $
G\left(X_{\tilde{\mathcal S}},
\mathcal C_{\tilde{\mathcal S}}
\right)$ is an implied contextuality scenario for $\tilde{\mathcal S}$.

To finally prove the theorem consider for contradiction, that $\tilde{\mathcal S}$ does not form a contextual instance of the constructed implied scenario. Then there must exist a noncontextual value assignment
\begin{equation}
v:X_{\tilde{\mathcal S}}\longrightarrow\{0,1\}
\end{equation}
satisfying $
v(P_i)=1, \forall i$,
and
$
\sum_{Q\in C}v(Q)=1,
\forall C\in\mathcal C_{\tilde{\mathcal S}}.
$ Further, consider an arbitrary projector $\pi_{ak}\in C_0$. By construction, there exists a complete context $C_{ak}$ containing both $P_{i(a)}$ and $\pi_{ak}$. Applying the normalization condition to this context, we obtain
\begin{equation}
\label{eq:normalisationFull}
v(P_{i(a)})
+
v(\pi_{ak})
+
\sum_{\substack{Q\in C_{ak}\\
Q\neq P_{i(a)},\,Q\neq\pi_{ak}}}
v(Q)
=1.
\end{equation}

Since $v(P_{i(a)})=1$, we have,
\begin{equation}
\label{eq:normalisationhalf}
v(\pi_{ak})
+
\sum_{\substack{Q\in C_{ak}\\
Q\neq P_{i(a)},\,Q\neq\pi_{ak}}}
v(Q)
=0.
\end{equation}

Every term on the left-hand side of Eq. \eqref{eq:normalisationhalf} is nonnegative because $v$ takes values in $\{0,1\}$. Therefore, $
v(\pi_{ak})=0,
\ \forall a,k$.

However, $C_0$ itself is a complete context belonging to $\mathcal C_{\tilde{\mathcal S}}$.  Then for the normalization condition to $C_0$, we must have $
\sum_{a=1}^{m}\sum_{k=1}^{r_a}
v(\pi_{ak})=1$. On the other hand, the preceding value assignments give $
\sum_{a=1}^{m}\sum_{k=1}^{r_a}
v(\pi_{ak})=0$. This constitutes a contradiction. Therefore, no noncontextual value assignment can simultaneously satisfy the required constraints. Consequently, $\tilde{\mathcal S}$ is a contextual instance of the implied contextuality scenario constructed by the probability preserving extended scenario $(\tilde{\mathcal S},\tilde{\mathcal M})$. This completes the proof.
\end{proof}

\subsection{Extended contextuality of classically simulable mixed-state preparations}\label{subsec:classicalSim}

We now investigate whether extended contextuality can arise from an ensemble of mixed quantum states whose original preparation-and-measurement statistics admit a classical description. In particular, we consider ensembles of mutually commuting density operators, for which all measurement statistics can be reproduced by a classical probabilistic model. We show that, despite this classical simulability, such ensembles may admit probability-preserving extensions exhibiting contextuality. This establishes a distinction between the classical simulability of an original preparation-and-measurement scenario and the contextuality of its extended quantum realization.

\begin{Lemma}
\label{lem:classicalSim}
  Let $\mathcal H_d\simeq\mathbb C^d$ be a Hilbert space of dimension $d\geq 3$, with an orthonormal basis $\{|i\rangle\}_{i=1}^{d}$. Consider the ensemble of density operators $
\mathcal S_d=\{\rho_i\}_{i=1}^{d}$,  with $\rho_i=\frac{I_d-|i\rangle\langle i|}{d-1}$. Then  all density operators in $\mathcal S_d$ commute, and the preparation-and-measurement statistics generated by this ensemble admit a classical probabilistic model for arbitrary POVMs. Moreover, the states in $\mathcal S_d$ are pairwise nonorthogonal, satisfying
    \begin{equation}
    \operatorname{Tr}(\rho_i\rho_j)
    =
    \frac{d-2}{(d-1)^2}>0,
    \qquad i\neq j.
    \label{eq:commuting_pair_overlap}
    \end{equation}
\end{Lemma}
  
\begin{proof}

To prove the first statement consider the density operators of the following form
\begin{equation}
\label{eq:state_form}
  \rho_i=\frac{I_d-|i\rangle\langle i|}{d-1}.  
\end{equation}
Since, $I_d-|i\rangle\langle i|$ is an orthogonal projector onto the $(d-1)$-dimensional subspace orthogonal to $|i\rangle$, it is positive semidefinite. Hence, $
\rho_i\geq 0$. Moreover, $
\operatorname{Tr}(\rho_i)=1$. Thus, every $\rho_i$ is a valid density operator. Using the completeness relation $
I_d=\sum_{k=1}^{d}|k\rangle\langle k|$, we can equivalently express these states as
\begin{equation}
\rho_i
=
\frac{1}{d-1}
\sum_{\substack{k=1\\k\neq i}}^{d}
|k\rangle\langle k|.
\label{eq:commuting_state_diagonal}
\end{equation}
All the density operators are therefore diagonal in the same orthonormal basis. In particular, for arbitrary $i,j$,
\begin{align}
\rho_i\rho_j
&=
\frac{1}{(d-1)^2}
(I_d-|i\rangle\langle i|)
(I_d-|j\rangle\langle j|)
\nonumber\\
&=
\frac{1}{(d-1)^2}
\big[
I_d-|i\rangle\langle i|
-|j\rangle\langle j|
+\delta_{ij}|i\rangle\langle i|
\big].
\label{eq:commuting_state_product}
\end{align}
This expression is symmetric under the interchange of $i$ and $j$. Hence, $
\rho_i\rho_j=\rho_j\rho_i$,
which implies
\begin{equation}
[\rho_i,\rho_j]=0,
\qquad\forall i,j.
\label{eq:commuting_property}
\end{equation}

We now prove explicitly that the preparation-and-measurement statistics of $\mathcal S_d$ admit a classical description. Consider a classical ontic space $
\Lambda=\{1,2,\ldots,d\}$,
and associate with each preparation $\rho_i$ the probability distribution
\begin{equation}
\mu_i(\lambda)
=
\begin{cases}
0, & \lambda=i,\\[2mm]
\dfrac{1}{d-1}, & \lambda\neq i.
\end{cases}
\label{eq:commuting_classical_distribution}
\end{equation}
Clearly, $
\mu_i(\lambda)\geq0$, and $\sum_{\lambda=1}^{d}\mu_i(\lambda)=1$. Let $\mathcal M=\{F_a\}_{a=1}^{m}$ be an arbitrary POVM acting on $\mathcal H_d$, satisfying $
F_a\geq0$, $\sum_{a=1}^{m}F_a=I_d$.
For each ontic state $\lambda$, we define the response function $
\xi(a|\lambda)
=
\langle\lambda|F_a|\lambda\rangle$.
Since every $F_a$ is positive semidefinite, $
\xi(a|\lambda)\geq0$. It's easy to check that $
\sum_{a=1}^{m}\xi(a|\lambda)=1$. Thus, $\xi(a|\lambda)$ defines a valid conditional probability distribution.

The classical probability of obtaining outcome $a$ for preparation $i$ is then
\begin{align}
p_{\mathrm{cl}}(a|i)
&=
\sum_{\lambda=1}^{d}
\mu_i(\lambda)\xi(a|\lambda)
\nonumber\\
&=
\frac{1}{d-1}
\sum_{\substack{\lambda=1\\\lambda\neq i}}^{d}
\langle\lambda|F_a|\lambda\rangle
\nonumber\\
&=
\operatorname{Tr}
\left[
\left(
\frac{1}{d-1}
\sum_{\substack{\lambda=1\\\lambda\neq i}}^{d}
|\lambda\rangle\langle\lambda|
\right)F_a
\right]
\nonumber\\
&=
\operatorname{Tr}(\rho_iF_a)=
p_{\mathrm Q}(a|i).
\label{eq:commuting_classical_simulation}
\end{align}

Therefore, the classical model reproduces the quantum probabilities for every preparation in $\mathcal S_d$ and every POVM on $\mathcal H_d$. In particular, the response function depends only on the POVM effect, and the preparation distributions preserve convex mixtures of the commuting density operators. Hence, the original ensemble admits a noncontextual classical description.

To prove the second statement we first note that for $i\neq j$, Eq.~\eqref{eq:commuting_state_product} becomes
\begin{equation}
\label{eq:newNonorthogonal}
\rho_i\rho_j
=
\frac{
I_d-|i\rangle\langle i|-|j\rangle\langle j|
}{(d-1)^2},
\end{equation}
because $\langle i|j\rangle=0$. Taking the trace of Eq. \eqref{eq:newNonorthogonal}, we obtain
\begin{align}
\operatorname{Tr}(\rho_i\rho_j)
&=
\frac{1}{(d-1)^2}
\left[
\operatorname{Tr}(I_d)
-\operatorname{Tr}(|i\rangle\langle i|)
-\operatorname{Tr}(|j\rangle\langle j|)
\right]
\nonumber\\
&=
\frac{d-2}{(d-1)^2}.
\label{eq:commuting_nonorthogonality}
\end{align}

Since $d\geq3$, we have $d-2>0$. Therefore,
\begin{equation}
\operatorname{Tr}(\rho_i\rho_j)>0,
\qquad\forall i\neq j,
\end{equation}
which proves that the states are pairwise nonorthogonal.
\end{proof}
\begin{Theorem}
\label{thm:stillContext}
There exist ensembles of quantum states $\mathcal S_d=\{\rho_i\}_{i=1}^{d}$ that exhibit extended contextuality despite admitting a classical simulation of their operational statistics.
\end{Theorem}

\begin{proof}
The proof of the theorem follows readily from Lemma \ref{lem:classicalSim} that states that $\mathcal S_d=\{\rho_i\}_{i=1}^{d}$, with $\rho_i$ taking the form of \eqref{eq:state_form} is classically simulable. Now, we consider the projective measurement $\mathcal M_0
=\{E_i=|i\rangle\langle i|\}_{i=1}^{d}$,
with $
E_i\geq0$, $\sum_{i=1}^{d}E_i=I_d$. For every preparation $\rho_i$ there exists a $E_i$ such that,
\begin{align}
\operatorname{Tr}(\rho_iE_i)
&=
\frac{1}{d-1}
\operatorname{Tr}
\left[
(I_d-|i\rangle\langle i|)
|i\rangle\langle i|
\right]
\nonumber\\
&=
\frac{1}{d-1}
\left[
\operatorname{Tr}(|i\rangle\langle i|)
-
\operatorname{Tr}(|i\rangle\langle i|)
\right]
\nonumber\\
&=0.
\label{eq:commuting_exclusion_zero}
\end{align}
Thus, every measurement outcome weakly antidistinguishes the set of preparations. It then follows from Theorem \ref{thm:sufficient_contextuality} that this ensemble exhibits extended contextuality.
\end{proof}

The preceding theorem establishes that classical simulability of the original preparations does not necessarily exclude contextuality in a compatible higher-dimensional realization. The distinction arises because the extended realization permits additional projective measurement contexts that are not part of the original operational description. In particular, the contextuality established above does not imply that the original commuting preparations themselves lack a classical ontological model.

We next establish an additional property of the family $\mathcal S_d$, namely, that its constituent states may retain the possibility of exhibiting extended contextuality even as they become arbitrarily close to one another and to the maximally mixed state with increasing Hilbert-space dimension.

\begin{Theorem}
Let $\mathcal S_d=\{\rho_i\}_{i=1}^{d}$ be the ensemble as defined in Lemma \ref{lem:classicalSim}. Then for every finite $d\geq3$, the ensemble $\mathcal S_d$ exhibits extended contextuality even when the preparations becomes asymptotically indistinguishable keeping the mutually commuting structure.
\end{Theorem}

\begin{proof}
We first calculate the trace distance between two distinct states $\rho_i$ and $\rho_j$.

Using the state in Eq.~\eqref{eq:state_form}, we obtain
\begin{align}
\rho_i-\rho_j
&=
\frac{I_d-|i\rangle\langle i|}{d-1}
-
\frac{I_d-|j\rangle\langle j|}{d-1}
\nonumber\\
&=
\frac{|j\rangle\langle j|-|i\rangle\langle i|}{d-1}.
\label{eq:commuting_difference_pair}
\end{align}

Since $i\neq j$, the vectors $|i\rangle$ and $|j\rangle$ are orthogonal. Hence, $\rho_i-\rho_j$ has eigenvalue $-1/(d-1)$ corresponding to $|i\rangle$, eigenvalue $1/(d-1)$ corresponding to $|j\rangle$, and eigenvalue zero on the remaining $(d-2)$-dimensional subspace. Now we know that, for any operator $A$, its trace norm is defined as $\|A\|_1= \operatorname{Tr}\sqrt{A^\dagger A}$, and for a Hermitian operator, the trace norm is equal to the sum of the absolute values of its eigenvalues. Therefore,
\begin{align}
\|\rho_i-\rho_j\|_1
&=
\left|-\frac1{d-1}\right|
+
\left|\frac1{d-1}\right|
+
\sum_{k=1}^{d-2}|0|
\nonumber\\
&=
\frac{2}{d-1}.
\label{eq:commuting_pair_norm}
\end{align}

It then follows that
\begin{equation}
D(\rho_i,\rho_j)
=
\frac12\|\rho_i-\rho_j\|_1
=
\frac{1}{d-1}.
\end{equation}

We now calculate the distance of each $\rho_i$ from the maximally mixed state $\omega_d=\frac{I_d}{d}$. From the definition of $\rho_i$ in Eq. \eqref{eq:state_form} we may write,
\begin{align}
\rho_i-\omega_d
&=
\frac{I_d-|i\rangle\langle i|}{d-1}
-
\frac{I_d}{d}
\nonumber\\
&=
\left(
\frac1{d-1}-\frac1d
\right)I_d
-
\frac{|i\rangle\langle i|}{d-1}
\nonumber\\
&=
\frac{I_d}{d(d-1)}
-
\frac{|i\rangle\langle i|}{d-1}.
\label{eq:commuting_difference_mixed}
\end{align}

Using the decomposition $
I_d
=
|i\rangle\langle i|
+
\sum_{\substack{k=1\\k\neq i}}^{d}
|k\rangle\langle k|$,
we can rewrite Eq.~\eqref{eq:commuting_difference_mixed} as
\begin{align}
\rho_i-\omega_d
&=
\left[
\frac{1}{d(d-1)}
-
\frac1{d-1}
\right]|i\rangle\langle i|
\nonumber\\
&\quad+
\frac{1}{d(d-1)}
\sum_{\substack{k=1\\k\neq i}}^{d}
|k\rangle\langle k|
\nonumber\\
&=
-\frac1d|i\rangle\langle i|
+
\frac{1}{d(d-1)}
\sum_{\substack{k=1\\k\neq i}}^{d}
|k\rangle\langle k|.
\label{eq:commuting_mixed_spectral}
\end{align}

Thus, the eigenvalues of $\rho_i-\omega_d$ are $
-\frac1d$ with multiplicity one, and $
\frac{1}{d(d-1)}$, with multiplicity $d-1$. Consequently,
\begin{align}
\|\rho_i-\omega_d\|_1
&=
\left|-\frac1d\right|
+
(d-1)\left|\frac{1}{d(d-1)}\right|
\nonumber\\
&=
\frac1d+\frac1d =
\frac2d.
\label{eq:commuting_mixed_norm}
\end{align}

Therefore,
\begin{equation}
D(\rho_i,\omega_d)
=
\frac12\|\rho_i-\omega_d\|_1
=
\frac1d.
\end{equation}

Since both distances are independent of the particular indices, we respectively obtain
\begin{align}
\max_{i\neq j}D(\rho_i,\rho_j)
=\frac1{d-1}, \ \ \max_iD(\rho_i,\omega_d)
=
\frac1d.
\end{align}
Now, taking the limit $d\rightarrow\infty$ gives
\begin{equation}
\lim_{d\rightarrow\infty}\frac1{d-1}=0,
\qquad
\lim_{d\rightarrow\infty}\frac1d=0.
\end{equation}

Hence, the states in the ensemble become arbitrarily close to one another and to the maximally mixed state respectively as the dimension increases. On the other hand, Lemma  \ref{lem:classicalSim}, establishes that for every finite $d\geq3$,
\begin{equation}
\operatorname{Tr}(\rho_i\rho_j)
=
\frac{d-2}{(d-1)^2}>0,
\qquad i\neq j,
\end{equation}
Moreover, from Theorem \ref{thm:stillContext} we get
\begin{equation}
\forall i, \ \operatorname{Tr}(\rho_iE_i)=0,
\ \ 
\text{with,} \ \sum_{i=1}^{d}E_i=I_d.
\end{equation}
This means the ensemble remains weakly antidistinguishable. Thus, the sufficient condition for extended contextuality remains satisfied for every finite dimension $d\geq3$, independently of how small the trace distances become.

Therefore, for any $\varepsilon>0$, one may choose an integer
\begin{equation}
d>\max\left\{2,\,1+\frac1\varepsilon\right\},
\end{equation}
so that $
D(\rho_i,\rho_j)<\varepsilon
\ \forall i\neq j$,
and $D(\rho_i,\omega_d)<\varepsilon
\ \forall i$. Nevertheless, the corresponding ensemble continues to admit an extended contextual realization. This completes the proof.
\end{proof}

The above result demonstrates that the existence of extended contextuality is not restricted to ensembles whose constituent states are widely separated in trace distance. In fact, one can construct families of mutually commuting and classically simulable mixed states that become arbitrarily close to one another and to the maximally mixed state as the Hilbert-space dimension increases, while continuing to satisfy the conditions for extended contextuality at every finite dimension.

This asymptotic statement should, however, be distinguished from robustness against experimental noise. Although the trace distances decrease with increasing dimension, the contextuality construction relies on exact zero-probability relations. Therefore, the persistence of extended contextuality established here does not by itself imply that the corresponding contextuality witnesses remain robust under finite experimental errors. Moreover, the asymptotic limit involves Hilbert spaces of increasing dimension, rather than convergence to a fixed state in a fixed Hilbert space.

\section{Connection of Extended contextuality with bipartite nonlocal correlations}\label{sec:bipartite}
\begin{Theorem}\label{thm:fullNon}
Consider a finite-dimensional bipartite quantum scenario generating fully nonlocal correlations $p(a,b|x,y)$. Let $
\mathcal{S}_{\boldsymbol{\alpha}}^{B} = \left\{\rho_{\alpha_x|x}^{B}\right\}_{x=1}^{n}$
be an ensemble of normalized states produced by steered subsystem at Bob's wing, obtained by selecting one outcome $\alpha_x$ from each of Alice's measurement settings. Additionally suppose that $ \operatorname{Tr}\left(\rho_{\alpha_x|x}^{B} \rho_{\alpha_{x'}|x'}^{B} \right)>0,
\ \ x\neq x'$. Then $\mathcal{S}_{\boldsymbol{\alpha}}^{B}$ exhibits extended contextuality.
\end{Theorem}

\begin{proof}
We first establish that full nonlocality implies weak
antidistinguishability of the corresponding ensemble of
steered preparations. Once this is established, the
extended contextuality of the ensemble follows directly
from Theorem 1.

Consider a bipartite quantum state $\rho_{AB}$ shared
between Alice and Bob, generating the fully nonlocal
correlations
\begin{equation}
p(a,b|x,y)
=
\operatorname{Tr}
\left[
(A_{a|x}\otimes B_{b|y})\rho_{AB}
\right],
\end{equation}
where $\{A_{a|x}\}_a$ and $\{B_{b|y}\}_b$ denote the
POVMs corresponding to Alice's and Bob's measurement
settings $x$ and $y$, respectively. For each measurement setting $x$ and outcome $a$ of
Alice, the corresponding normalized steered state on
Bob's subsystem is given by
\begin{equation}
\rho^B_{a|x}
=
\frac{
\operatorname{Tr}_A
\left[
(A_{a|x}\otimes I_B)\rho_{AB}
\right]
}{
p(a|x)
},
\end{equation}
where $ p(a|x)
=\operatorname{Tr}
\left[
(A_{a|x}\otimes I_B)\rho_{AB}
\right]$.

Now, for an arbitrary set of outcomes $\boldsymbol{\alpha}=(\alpha_1,\ldots,\alpha_n)$ for each of the $n$ measurements, consider the corresponding ensemble of steered states as $
\mathcal S^B_{\boldsymbol{\alpha}} =\left\{
\rho^B_{\alpha_x|x}
\right\}_{x=1}^{n}$. We now prove that this ensemble must be weakly
antidistinguishable by contradiction. To do this suppose that
$\mathcal S^B_{\boldsymbol{\alpha}}$ is not weakly
antidistinguishable. Then, by Definition \ref{def:weakAnti}, for
every POVM on Bob's subsystem, there exists at
least one measurement outcome that has a strictly
positive probability for every state in
$\mathcal S^B_{\boldsymbol{\alpha}}$.

In particular, for every measurement setting $y$
of Bob, there exists at least one outcome
$b=\beta_y$ such that
\begin{equation}
\operatorname{Tr}
\left[
B_{\beta_y|y}\rho^B_{\alpha_x|x}
\right]
>0,
\qquad
\forall x.
\label{eq:positive_steered_probabilities}
\end{equation}

Selecting one such outcome for each measurement
setting $y$, we define
\begin{equation}
\boldsymbol{\beta}
=
(\beta_1,\ldots,\beta_{n'}),
\end{equation}
where $n'$ denotes the number of Bob's measurement
settings. Now, using the definition of the conditional state,
we may write
\begin{align}
&p(a=\alpha_x,b=\beta_y|x,y)
\nonumber\\
&=
\operatorname{Tr}
\left[
(A_{\alpha_x|x}\otimes B_{\beta_y|y})
\rho_{AB}
\right]
\nonumber\\
&=
p(a=\alpha_x|x)
\operatorname{Tr}
\left[
B_{\beta_y|y}
\rho^B_{\alpha_x|x}
\right].
\label{eq:joint_probability_factorization}
\end{align}

Since $p(a=\alpha_x|x)>0$, and the second
factor is strictly positive by
Eq.~\eqref{eq:positive_steered_probabilities},
we obtain
\begin{equation}
p(a=\alpha_x,b=\beta_y|x,y)>0,
\qquad
\forall x,y.
\label{eq:positive_joint_probabilities}
\end{equation}

Consider now the local deterministic correlation
\begin{equation}
D_{\boldsymbol{\alpha},\boldsymbol{\beta}}
(a,b|x,y)
=
\delta_{a,\alpha_x}\delta_{b,\beta_y},
\end{equation}
in which Alice always outputs $\alpha_x$ for
measurement setting $x$, while Bob always outputs
$\beta_y$ for measurement setting $y$.

Since the number of measurement settings is finite,
Eq.~\eqref{eq:positive_joint_probabilities} implies
that
\begin{equation}
q
:=
\min_{x,y}
p(a=\alpha_x,b=\beta_y|x,y)>0.
\label{eq:positive_local_weight}
\end{equation}

Therefore, for every $a,b,x,y$,
\begin{equation}
p(a,b|x,y)
\geq
qD_{\boldsymbol{\alpha},\boldsymbol{\beta}}
(a,b|x,y).
\label{eq:local_component_inequality}
\end{equation}

Indeed, whenever
$D_{\boldsymbol{\alpha},\boldsymbol{\beta}}(a,b|x,y)=1$,
the inequality follows directly from the
definition of $q$. For all other outcomes,
the deterministic correlation vanishes, and the
inequality follows from the nonnegativity of
$p(a,b|x,y)$.

Now, for $0<q<1$, we define
\begin{equation}
p_{NS}(a,b|x,y)
=
\frac{
p(a,b|x,y)
-
qD_{\boldsymbol{\alpha},\boldsymbol{\beta}}
(a,b|x,y)
}{
1-q
}.
\label{eq:constructed_ns_distribution}
\end{equation}

Equation~\eqref{eq:local_component_inequality}
ensures that $p_{NS}(a,b|x,y)$ is nonnegative.
Moreover,
\begin{align}
\sum_{a,b}p_{NS}(a,b|x,y)
&=
\frac{1}{1-q}
\left[
\sum_{a,b}p(a,b|x,y)
\right.
\nonumber\\
&\qquad\left.
-q\sum_{a,b}
D_{\boldsymbol{\alpha},\boldsymbol{\beta}}
(a,b|x,y)
\right]
\nonumber\\
&=
\frac{1-q}{1-q}
=1.
\end{align}
Since both $p$ and
$D_{\boldsymbol{\alpha},\boldsymbol{\beta}}$
are nonsignaling, their affine combination
$p_{NS}$ is also nonsignaling. Thus, we obtain a valid decomposition
\begin{align}
p(a,b|x,y)
&=
qD_{\boldsymbol{\alpha},\boldsymbol{\beta}}
(a,b|x,y)
\nonumber\\
&\quad+
(1-q)p_{NS}(a,b|x,y),
\label{eq:nonzero_local_decomposition}
\end{align}
where $q>0$ and
$D_{\boldsymbol{\alpha},\boldsymbol{\beta}}$
is a local deterministic correlation. If $q=1$,
the original distribution itself equals this
local deterministic correlation, giving the
same conclusion.

Consequently, the local content satisfies $
\mathrm{LC}(p)\geq q>0$. However, the correlations are assumed to exhibit
full nonlocality, which requires $
\mathrm{LC}(p)=0$ as asserted in Definition \ref{def: fullNon}. This is a contradiction. Therefore, our assumption
that $\mathcal S^B_{\boldsymbol{\alpha}}$ is not
weakly antidistinguishable must be false.

Hence, for every admissible outcome selection
$\boldsymbol{\alpha}$, there exists a POVM
$\mathcal M_{\boldsymbol{\alpha}}
=\{E_x\}_{x=1}^{n}$ on Bob's subsystem such that $E_x\geq0$, with $\sum_{x=1}^{n}E_x=I_B$,
and
\begin{equation}
\operatorname{Tr}
\left[
E_x\rho^B_{\alpha_x|x}
\right]
=0,
\qquad
\forall x.
\label{eq:full_nonlocality_antidistinguishability}
\end{equation}

Thus, the ensemble of steered preparations
$\mathcal S^B_{\boldsymbol{\alpha}}$ is antidistinguishable and thereby its also weakly
antidistinguishable. Finally, according to the demand of the theorem additionally we have,
\begin{equation}
\operatorname{Tr}
\left(
\rho^B_{\alpha_x|x}
\rho^B_{\alpha_{x'}|x'}
\right)>0,
\qquad
\forall x\neq x',
\end{equation}
i.e., $\mathcal S^B_{\boldsymbol{\alpha}}$
is a pairwise nonorthogonal ensemble of
weakly antidistinguishable quantum states. It then follows directly from Theorem \ref{thm:sufficient_contextuality} that
$\mathcal S^B_{\boldsymbol{\alpha}}$ admits a
probability-preserving extended scenario in which
the corresponding pure-state preparations form a
contextual instance of a finite implied
contextuality scenario. Hence, $\mathcal S^B_{\boldsymbol{\alpha}}$
exhibits extended contextuality.
\end{proof}

We now illustrate Theorem \ref{thm:fullNon} through an explicit bipartite quantum
scenario exhibiting full nonlocality. Consider the maximally entangled
state of two four-dimensional systems,
$|\Omega_4\rangle_{AB}
=\frac{1}{2}\sum_{j,k=0}^{1}|jk\rangle_A|jk\rangle_B$.
Alice and Bob each possess two qubits and perform measurements
associated with the Mermin--Peres magic square
\cite{Peres1990,mermin90},
\begin{equation}
\begin{array}{ccc}
Z\otimes I & I\otimes Z & Z\otimes Z\\
I\otimes X & X\otimes I & X\otimes X\\
Z\otimes X & X\otimes Z & Y\otimes Y
\end{array},
\label{eq:magic_square_example}
\end{equation}
where $X,Y,Z$ are the Pauli matrices. Alice chooses one of the
three rows, while Bob chooses one of the three columns, and
each party jointly measures the three commuting observables
in the selected row or column. The products of the observables
in every row equal $I_4$, whereas the products in the three
columns are $I_4,I_4,-I_4$, respectively.

The parties win the corresponding Bell game whenever their
outcomes agree at the intersection of the selected row and
column. Since all the observables in
Eq.~\eqref{eq:magic_square_example} are real symmetric,
the maximally entangled state satisfies
$(M_{xy}\otimes M_{xy})|\Omega_4\rangle
=|\Omega_4\rangle$ for every observable $M_{xy}$ appearing
in the square. Consequently, the quantum strategy wins
with certainty, giving $\omega_Q=1$.

On the other hand, no deterministic local strategy can satisfy
all the winning conditions, since the product of Alice's
predetermined outcomes over all nine positions must be $+1$,
whereas the corresponding product of Bob's outcomes must be
$-1$. Thus, for uniformly distributed inputs, the maximum
local winning probability satisfies $\omega_L\leq 8/9$.
Now consider an EPR2 decomposition
$p=q_Lp_L+(1-q_L)p_{NS}$. Since any nonsignaling
correlation has winning probability at most one, we obtain
\begin{equation}
1=\omega_Q
\leq \frac{8q_L}{9}+(1-q_L)
=1-\frac{q_L}{9}.
\label{eq:magic_full_nonlocality}
\end{equation}
This implies $q_L=0$, establishing that the resulting
bipartite correlations exhibit full nonlocality.

We next consider the preparations steered on Bob's subsystem.
For Alice's three measurement settings, select the joint
outcome $(+1,+1,+1)$ in each row. The corresponding common
eigenvectors on Alice's side are
$|a_1\rangle=|00\rangle$,
$|a_2\rangle=|++\rangle$, and
$|a_3\rangle=(|00\rangle+|01\rangle+|10\rangle-|11\rangle)/2$,
where $|\pm\rangle=(|0\rangle\pm|1\rangle)/\sqrt{2}$.
Each selected outcome occurs with probability $1/4$.
Since
$(\langle a_x|\otimes I)|\Omega_4\rangle
=|a_x^*\rangle/2$, and all the selected eigenvectors
are real, the corresponding normalized steered states
are given by
\begin{equation}
\begin{aligned}
|\psi_1\rangle &= |00\rangle,\\
|\psi_2\rangle &= \frac{1}{2}
(|00\rangle+|01\rangle+|10\rangle+|11\rangle),\\
|\psi_3\rangle &= \frac{1}{2}
(|00\rangle+|01\rangle+|10\rangle-|11\rangle).
\end{aligned}
\label{eq:magic_steered_states}
\end{equation}
Let $\mathcal S^B_{\boldsymbol{\alpha}}
=\{P_i=|\psi_i\rangle\langle\psi_i|\}_{i=1}^{3}$,
where $\boldsymbol{\alpha}$ denotes the selected outcome
assignment. A direct calculation gives
$\langle\psi_i|\psi_j\rangle=1/2$ for every $i\neq j$.
Hence, $\operatorname{Tr}(P_iP_j)=1/4>0$, showing that
the steered preparations are pairwise nonorthogonal.

To establish their weak antidistinguishability, consider
Bob's third-column measurement, whose eigenvectors are
the four Bell states
$|\Phi^\pm\rangle=(|00\rangle\pm|11\rangle)/\sqrt{2}$
and $|\Psi^\pm\rangle=(|01\rangle\pm|10\rangle)/\sqrt{2}$.
Define the corresponding rank-one projectors
$Q_1=|\Phi^+\rangle\langle\Phi^+|$,
$Q_2=|\Phi^-\rangle\langle\Phi^-|$,
$Q_3=|\Psi^+\rangle\langle\Psi^+|$, and
$Q_4=|\Psi^-\rangle\langle\Psi^-|$.
They form a complete PVM, satisfying
$\sum_{j=1}^{4}Q_j=I_4$. Their probabilities for
the three steered preparations are
\begin{equation}
\left[\operatorname{Tr}(P_iQ_j)\right]_{ij}
=
\begin{pmatrix}
1/2&1/2&0&0\\
1/2&0&1/2&0\\
0&1/2&1/2&0
\end{pmatrix}.
\label{eq:magic_exclusion_table}
\end{equation}
In particular,
$\operatorname{Tr}(P_3Q_1)
=\operatorname{Tr}(P_2Q_2)
=\operatorname{Tr}(P_1Q_3)
=\operatorname{Tr}(P_1Q_4)=0$.
Thus, every measurement outcome excludes at least one
of the steered preparations, establishing their weak
antidistinguishability.

We finally construct an implied contextuality scenario
for $\mathcal S^B_{\boldsymbol{\alpha}}$. Introduce three
additional rank-one projectors
$R_i=|r_i\rangle\langle r_i|$, where
\begin{equation}
\begin{aligned}
|r_1\rangle&=
\frac{|\Phi^-\rangle-|\Psi^+\rangle}{\sqrt{2}},
|r_2\rangle&=
\frac{|\Phi^+\rangle-|\Psi^+\rangle}{\sqrt{2}},
|r_3\rangle&=|11\rangle.
\end{aligned}
\label{eq:magic_implied_vectors}
\end{equation}
Consider the following four complete rank-one projective
contexts:
\begin{equation}
\begin{aligned}
C_0&=\{Q_1,Q_2,Q_3,Q_4\}, \
C_1=\{P_3,Q_1,R_1,Q_4\},\\
C_2&=\{P_2,Q_2,R_2,Q_4\}, \
C_3=\{P_1,Q_3,R_3,Q_4\}.
\end{aligned}
\label{eq:magic_contexts}
\end{equation}
Their completeness follows from
$|\psi_3\rangle=(|\Phi^-\rangle+|\Psi^+\rangle)/\sqrt{2}$,
$|\psi_2\rangle=(|\Phi^+\rangle+|\Psi^+\rangle)/\sqrt{2}$,
and the orthogonality of $|00\rangle,|11\rangle,
|\Psi^+\rangle,|\Psi^-\rangle$.
Furthermore, each $Q_j$ and $R_i$ is orthogonal to at
least one preparation projector $P_i$, so these are
implied projectors in the sense of Definition 3.

\begin{figure}[t]
\centering
\begin{tikzpicture}[
    scale=0.78,
    every node/.style={font=\scriptsize},
    prep/.style={circle,draw=black,fill=red!45,
                 minimum size=7mm,inner sep=0pt},
    anti/.style={circle,draw=black,fill=blue!25,
                 minimum size=7mm,inner sep=0pt},
    implied/.style={circle,draw=black,fill=green!25,
                    minimum size=7mm,inner sep=0pt},
    edge/.style={line width=0.85pt}
]

\node[anti] (Q4) at (0,2.3) {$Q_4$};
\node[anti] (Q1) at (-1.25,0.8) {$Q_1$};
\node[anti] (Q2) at (1.25,0.8) {$Q_2$};
\node[anti] (Q3) at (0,-1.0) {$Q_3$};

\node[prep] (P3) at (-3.25,1.3) {$P_3$};
\node[implied] (R1) at (-2.1,2.9) {$R_1$};

\node[prep] (P2) at (3.25,1.3) {$P_2$};
\node[implied] (R2) at (2.1,2.9) {$R_2$};

\node[prep] (P1) at (-1.25,-3.0) {$P_1$};
\node[implied] (R3) at (1.25,-3.0) {$R_3$};

\draw[edge,blue!75!black] (Q1)--(Q2);
\draw[edge,blue!75!black] (Q1)--(Q3);
\draw[edge,blue!75!black] (Q1)--(Q4);
\draw[edge,blue!75!black] (Q2)--(Q3);
\draw[edge,blue!75!black] (Q2)--(Q4);
\draw[edge,blue!75!black] (Q3)--(Q4);

\draw[edge,red!75!black] (P3)--(Q1);
\draw[edge,red!75!black] (P3)--(R1);
\draw[edge,red!75!black] (P3)--(Q4);
\draw[edge,red!75!black] (Q1)--(R1);
\draw[edge,red!75!black] (Q1)--(Q4);
\draw[edge,red!75!black] (R1)--(Q4);

\draw[edge,green!55!black] (P2)--(Q2);
\draw[edge,green!55!black] (P2)--(R2);
\draw[edge,green!55!black] (P2)--(Q4);
\draw[edge,green!55!black] (Q2)--(R2);
\draw[edge,green!55!black] (Q2)--(Q4);
\draw[edge,green!55!black] (R2)--(Q4);

\draw[edge,violet!75!black] (P1)--(Q3);
\draw[edge,violet!75!black] (P1)--(R3);
\draw[edge,violet!75!black] (P1)--(Q4);
\draw[edge,violet!75!black] (Q3)--(R3);
\draw[edge,violet!75!black] (Q3)--(Q4);
\draw[edge,violet!75!black] (R3)--(Q4);

\node[blue!75!black] at (0,0.9) {$C_0$};
\node[red!75!black] at (-2.35,2.15) {$C_1$};
\node[green!55!black] at (2.35,2.15) {$C_2$};
\node[violet!75!black] at (0,-2.15) {$C_3$};

\end{tikzpicture}
\caption{A schematic representation of the implied
contextuality scenario generated by three steered
preparations. Orange vertices denote preparation
projectors $P_i$, blue vertices denote the
antidistinguishing projectors $Q_j$, and green vertices
denote additional implied projectors $R_i$. Edges of the
same color belong to the same complete projective context.}
\label{fig:magic_contextuality_graph}
\end{figure}
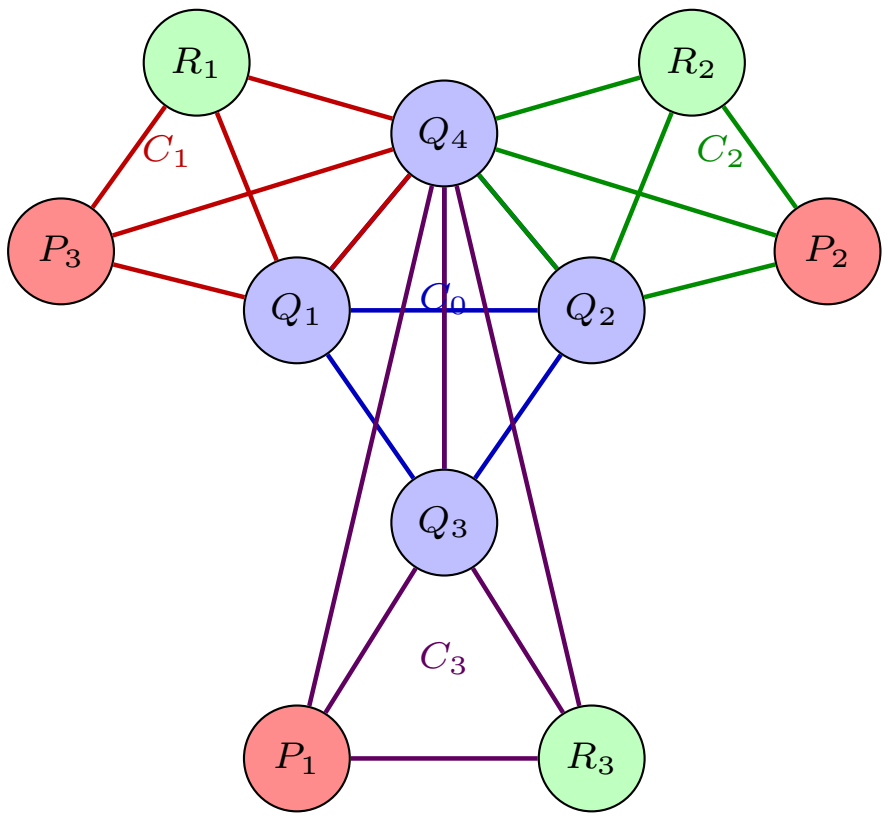

Therefore,
$X_{\mathcal S}
=\{P_1,P_2,P_3,Q_1,Q_2,Q_3,Q_4,R_1,R_2,R_3\}$
satisfies
$\mathcal S^B_{\boldsymbol{\alpha}}\subseteq X_{\mathcal S}$
and
$X_{\mathcal S}\setminus\mathcal S^B_{\boldsymbol{\alpha}}
\subseteq\mathcal I(\mathcal S^B_{\boldsymbol{\alpha}})$.
Taking $\mathcal C_{\mathcal S}=\mathcal C(X_{\mathcal S})$
gives an implied contextuality scenario. Its four
relevant contexts are illustrated in
Fig.~\ref{fig:magic_contextuality_graph}.

To demonstrate contextuality, suppose that a consistent
noncontextual value assignment exists, satisfying
$v(P_1)=v(P_2)=v(P_3)=1$. Applying the normalization
condition to the contexts $C_1,C_2,C_3$, respectively,
we obtain $v(Q_1)=v(Q_2)=v(Q_3)=v(Q_4)=0$.
However, $C_0$ is a complete projective context and
therefore requires
\begin{equation}
\sum_{j=1}^{4}v(Q_j)=1,
\end{equation}
which contradicts the preceding assignments.
Hence, no consistent value assignment satisfying the
preparation constraints exists, and
$\mathcal S^B_{\boldsymbol{\alpha}}$ forms a contextual
instance of the implied contextuality scenario.

Thus, we have explicitly constructed fully nonlocal
bipartite correlations whose pairwise nonorthogonal
steered preparations are weakly antidistinguishable
and exhibit state-based contextuality. Since these
preparations are already pure, their contextuality also
provides an instance of extended contextuality without
requiring an additional purification.

\section{Operational implication of extended contextuality in Communication}
\label{sec:communication_application}

We now demonstrate an operational application of extended
contextuality through a one-way communication task. In
particular, we construct a scenario in which the original
mixed-state preparations used in the communication task admit a classical probabilistic
description, while their extended realization supports a
quantum communication advantage over a classical system
of the same logical dimension. The construction employs
the orthogonality graph of the Yu--Oh's thirteen-ray set
\cite{YuOh2012}, whose connection with quantum
communication has previously been investigated in
\cite{SahaHorodeckiPawlowski2019}.

\subsection{Description of the tools for the communication task}

Consider the three mutually commuting qutrit states
introduced in Sec.~\ref{subsec:classicalSim},
$\mathcal S=\{\rho_i\}_{i=1}^{3}$, where
$\rho_i=(I_3-|i\rangle\langle i|)/2$. As established
in Lemma \ref{lem:classicalSim}, their measurement statistics admit a
classical probabilistic model for arbitrary POVMs.
We now introduce an auxiliary qutrit system $R$ and
consider the following purifications in
$\mathcal K=\mathbb C^3\otimes\mathbb C^3$:
\begin{equation}
\begin{aligned}
|\psi_1\rangle=\frac{|22\rangle-|33\rangle}{\sqrt{2}}, \ 
|\psi_2\rangle=\frac{|11\rangle+|33\rangle}{\sqrt{2}}, \ 
|\psi_3\rangle=\frac{|11\rangle+|22\rangle}{\sqrt{2}}.
\end{aligned}
\label{eq:communication_purifications}
\end{equation}
These states satisfy
$\operatorname{Tr}_R(|\psi_i\rangle\langle\psi_i|)
=\rho_i$ for every $i$. Thus, the three original
classically simulable preparations are recovered
exactly by tracing out the auxiliary system.
Moreover, $|\langle\psi_i|\psi_j\rangle|=1/2$
for every $i\neq j$, so their pairwise
nonorthogonality is preserved.

All three purifications belong to the subspace
$\mathcal K_0=\operatorname{span}
\{|11\rangle,|22\rangle,|33\rangle\}$.
Identifying $|jj\rangle$ with the standard basis
vector $e_j\in\mathbb C^3$, the three states
correspond to the rays $(0,1,-1)$, $(1,0,1)$,
and $(1,1,0)$, respectively. Their projectors,
denoted by $P_i=|\psi_i\rangle\langle\psi_i|$,
form a contextual set according to Definition \ref{def:contextuality_pure},
since the computational-basis projective measurement
weakly antidistinguishes them.

We now enlarge the set of projectors by considering
the following thirteen unnormalized vectors in
$\mathcal K_0\simeq\mathbb C^3$:
\begin{equation}
\begin{aligned}
&v_1=(1,0,0), \ 
v_2=(0,1,0), \
v_3=(0,0,1),\\
&v_4=(0,1,1), \
v_5=(0,1,-1), \
v_6=(1,0,1), \\
&v_7=(1,0,-1), \
v_8=(1,1,0), \
v_9=(1,-1,0),\\
&v_{10}=(1,1,1), \
v_{11}=(1,1,-1), \
v_{12}=(1,-1,1),\\
&v_{13}=(-1,1,1).
\end{aligned}
\label{eq:extended_thirteen_rays}
\end{equation}
These constitute the Yu--Oh's thirteen-ray set
\cite{YuOh2012}. For every $v\in V
:=\{v_1,\ldots,v_{13}\}$, define the normalized
pure state
$|\phi_v\rangle=\|v\|^{-1}
\sum_{j=1}^{3}v_j|jj\rangle$
and its projector $\Pi_v=|\phi_v\rangle
\langle\phi_v|$.

Importantly, the original three preparations are
contained in this enlarged set, since
$P_1=\Pi_{v_5}$, $P_2=\Pi_{v_6}$, and
$P_3=\Pi_{v_8}$. Furthermore, every remaining
projector is orthogonal to at least one of
$P_1,P_2,P_3$. In particular,
$\Pi_{v_1},\Pi_{v_4},\Pi_{v_{10}}$ are orthogonal
to $P_1$,
$\Pi_{v_2},\Pi_{v_7},\Pi_{v_{11}}$ to $P_2$,
and $\Pi_{v_3},\Pi_{v_9},\Pi_{v_{12}}$ to $P_3$,
while $\Pi_{v_{13}}$ is orthogonal to all three.
Therefore, all ten additional projectors belong
to the implied projector set $\mathcal I(\widetilde
{\mathcal S})$, where $\widetilde{\mathcal S}
=\{P_1,P_2,P_3\}$.

To obtain complete projective contexts in the full
nine-dimensional Hilbert space, let $\mathcal T$
be the six rank-one projectors onto the orthonormal
vectors $\{|jk\rangle:j\neq k\}$. Every element
of $\mathcal T$ is also implied by
$\widetilde{\mathcal S}$. Consequently,
$X=\{\Pi_v:v\in V\}\cup\mathcal T$, together with
$\mathcal C(X)$, defines an implied contextuality
scenario. In particular, the four complete contexts
$\{\Pi_{v_1},\Pi_{v_2},\Pi_{v_3}\}\cup\mathcal T$
and
$\{P_1,\Pi_{v_1},\Pi_{v_4}\}\cup\mathcal T$,
$\{P_2,\Pi_{v_2},\Pi_{v_7}\}\cup\mathcal T$,
$\{P_3,\Pi_{v_3},\Pi_{v_9}\}\cup\mathcal T$
establish a contextual instance. Indeed, assigning
$v(P_i)=1$ for all three preparations forces the
values of every projector in $\mathcal T$ and
$\Pi_{v_1},\Pi_{v_2},\Pi_{v_3}$ to vanish,
contradicting the normalization of the first
context.

The extension also preserves the classical nature
of the reduced preparations. For every $v\in V$,
tracing out $R$ gives
\begin{equation}
\rho_v=\operatorname{Tr}_R(\Pi_v)
=\sum_{j=1}^{3}
\frac{|v_j|^2}{\|v\|^2}|j\rangle\langle j|.
\label{eq:communication_reduced_states}
\end{equation}
Hence, $[\rho_u,\rho_v]=0$ for all $u,v\in V$.
Their statistics admit the classical model
$\mu_v(j)=|v_j|^2/\|v\|^2$ with response functions
$\xi(b|j)=\langle j|E_b|j\rangle$ for arbitrary
POVMs $\{E_b\}$. Thus, even the enlarged collection
of thirteen reduced preparations remains classically
simulable. The additional ten preparations correspond
to measurements and states available in the extended
realization, rather than preparations assumed to be
available in the original three-state experiment.

\subsection{Quantum advantage in the communication task powered by extended contextuality}

Consider a one-way communication game between Alice and Bob involving $13$ number of possible labels and a publicly known collection of $24$ prescribed
pairs of distinct labels. In each round, a referee uniformly selects
one of these pairs and randomly chooses one of its two labels, denoted
by $x$, with equal probability. Alice receives $x$, while Bob is
informed only of the selected pair. Alice is allowed to send a single
three-level system, either a classical trit or a quantum qutrit, to
Bob, without any preshared entanglement. Based on the received message
and his knowledge of the pair, Bob must identify $x$. The objective
is to maximize their average winning probability, defined as the
probability that Bob correctly identifies Alice's label.

Now, to explicitly define the role of Alice and Bob in the communication task let us first consider $\mathscr{G}_{13}=(V,E)$ denote the orthogonality graph of
the thirteen rays, where
$\{u,v\}\in E$ if and only if
$\langle\phi_u|\phi_v\rangle=0$.
This graph contains $|V|=13$ vertices and
$|E|=24$ edges. The task runs in the following way. In each round of the task, a referee uniformly selects an edge
$e=\{u,v\}\in E$ and chooses one of its endpoints
$x\in\{u,v\}$ with equal probability. Alice receives
$x$, while Bob receives the edge $e$. Alice is allowed
to communicate either one classical trit or one quantum
qutrit, and Bob must identify which endpoint was
given to Alice. Their average winning probability is
\begin{equation}
W=\frac{1}{2|E|}
\sum_{\{u,v\}\in E}
\left[
p(\hat{x}=u|u,e)+
p(\hat{x}=v|v,e)
\right].
\label{eq:extended_communication_score}
\end{equation}

\emph{Quantum strategy:} Suppose that Alice has a fixed encoding rule, namely, for input $x$, Alice always prepares the state $|\phi_x\rangle$ independent of the edge.
Since all thirteen states belong to $\mathcal K_0$,
a fixed isometry $U:\mathcal K_0\rightarrow
\mathbb C^3$, defined by $U|jj\rangle=|j\rangle$,
allows the encoding to be communicated using a
single logical qutrit. ABob can apply the inverse
isometry, or equivalently perform the corresponding
projective measurement directly on the encoded qutrit. s Bob always receive an edge from the referee he does not know the exact level. Therefore, for the received edge $e=\{u,v\}$, Bob performs
the three-outcome measurement
$\{\Pi_u,\Pi_v,I_{\mathcal K_0}-\Pi_u-\Pi_v\}$.
Since $u$ and $v$ are adjacent,
$\Pi_u\Pi_v=0$. Thus, when Alice prepares
$|\phi_u\rangle$, Bob identifies $u$ with
certainty, and similarly for $v$, while the outcome corresponding to $I_{\mathcal K_0}-\Pi_u-\Pi_v$ never occurs. Therefore the quantum success probability is,
\begin{equation}
W_Q=1.
\label{eq:extended_comm_quantum_bound}
\end{equation}

\emph{Optimal classical strategy:} In classical strategy Alice is allowed to convey a trit to Bob. A deterministic classical trit encoding assigns
one of three messages to each vertex, described
by a map $c:V\rightarrow\{1,2,3\}$. In other word, for each of the vertex label $u$ Alice sends either $1$,$2$, or $3$ whose exact encoding is predecided and known to Bob. Given that Bob has access to an edge, he can perfectly identify Alice's input if he receives distinct messages from Alice corresponding to the two endpoints of that edge. If he
receive the same message, his optimal success
probability is $1/2$, owing to the uniform choice
of endpoints \cite{Amaral2018}. Such edges, whose endpoints are assigned the same number, are equivalent to monochromatic edges in a graph coloring, where both endpoints of an edge are assigned the same color. Denoting by $m(c)$ the number of such
monochromatic edges, we obtain the success probability with which Bob can correctly guess a vertex as
\begin{equation}\label{eq:classical_success}
   W(c)=1-\frac{m(c)}{2|E|}
\end{equation}
We now establish that the minimum number of monochromatic
edges is exactly one. First, suppose, for contradiction,
that a proper three-coloring exists, i.e., every edge
connects vertices assigned different colors. Since the
basis vertices $v_1,v_2,v_3$ form a triangle, they must
receive three distinct colors, which we take to be
$1,2,3$, respectively. Moreover, the pairs $(v_4,v_5)$,
$(v_6,v_7)$, and $(v_8,v_9)$ consist of mutually
orthogonal vectors and are orthogonal to $v_1,v_2,v_3$,
respectively. Consequently, the two vertices in these
pairs must receive the colors $\{2,3\}$, $\{1,3\}$,
and $\{1,2\}$, respectively. Now consider the remaining four vertices
$v_{10},v_{11},v_{12},v_{13}$. Each is adjacent to
exactly one vertex from each of the preceding three
pairs. In particular, their respective neighboring
triples are $(v_5,v_7,v_9)$, $(v_4,v_6,v_9)$,
$(v_4,v_7,v_8)$, and $(v_5,v_6,v_8)$.
Let the first and second vertices of each pair
be denoted by $+$ and $-$, respectively.
The four neighboring triples then correspond to
the sign patterns $(-,-,-)$, $(+,+,-)$, $(+,-,+)$,
and $(-,+,+)$, all having an odd number of
negative signs.

For any assignment of the three available color pairs,
there exist exactly two complementary sign patterns
for which the selected neighboring vertices have
three distinct colors. Since these patterns are
complementary, one has an odd number of negative
signs and the other an even number. Therefore, one
of the four vertices $v_{10},v_{11},v_{12},v_{13}$
must be adjacent to vertices of all three colors.
Such a vertex cannot be assigned any of the three
colors without producing a monochromatic edge,
contradicting the assumption of a proper
three-coloring. Hence, $m(c)\geq 1$ for every
classical trit encoding.

On the other hand, the following explicit assignment
\begin{equation}
\begin{aligned}
(c(v_1),\ldots,c(v_{13}))=
(&1,1,2,2,3,2,3,
 3,1,2,3,1,1)
\end{aligned}
\label{eq:optimal_classical_coloring}
\end{equation}
produces exactly one monochromatic edge, namely
$\{v_1,v_2\}$. Thus, the lower bound is achievable,
and $\min_c m(c)=1$. Since shared randomness
generates only convex combinations of deterministic
strategies, it cannot improve the optimal winning
probability. Substituting $|E|=24$ into
Eq.~\eqref{eq:classical_success}, we obtain the
tight classical trit bound
\begin{equation}
W_C^{\max}=1-\frac{1}{48}=\frac{47}{48}<W_Q=1.
\label{eq:optimal_classical_bound}
\end{equation}
Therefore, the impossibility of perfectly distinguishing
all prescribed pairs using three classical messages,
as characterized by the chromatic number $\chi(G)=4$,
establishes the quantum communication advantage.

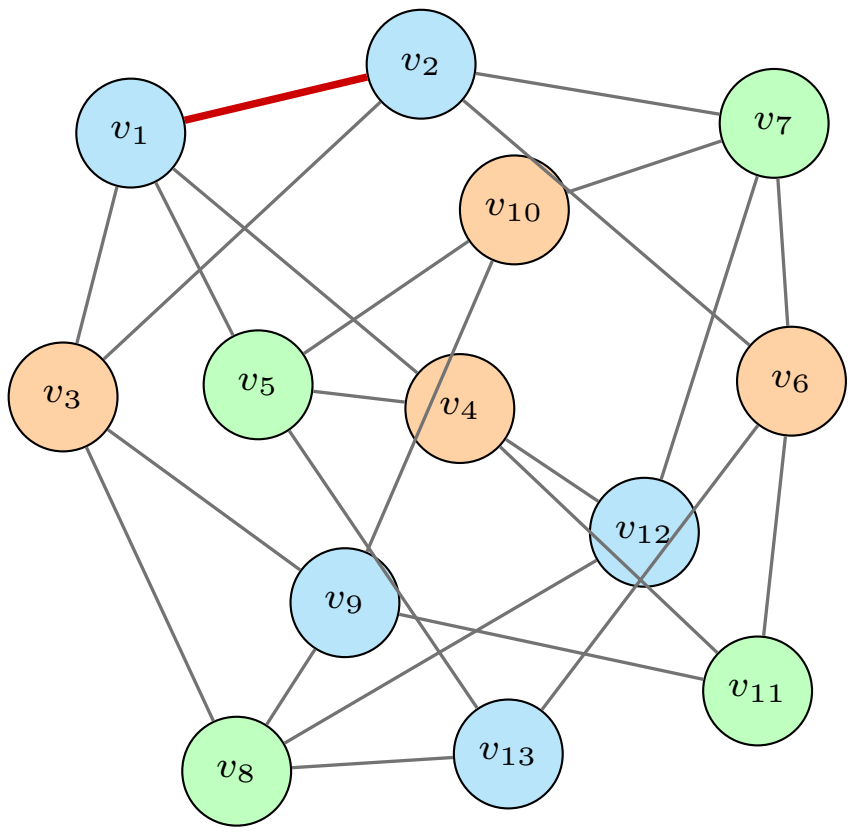
\begin{figure}[t]
  \centering
  \begin{tikzpicture}[scale=0.73, every node/.style={font=\scriptsize},
      vertex/.style={circle,draw=black,minimum size=7.2mm,inner sep=0pt},
      edge/.style={line width=0.62pt,draw=black!55}]
    \node[vertex,fill=cyan!25] (v1) at (-2.931,2.595) {$v_{1}$};
    \node[vertex,fill=cyan!25] (v2) at (-0.300,3.219) {$v_{2}$};
    \node[vertex,fill=orange!35] (v3) at (-3.544,0.204) {$v_{3}$};
    \node[vertex,fill=orange!35] (v4) at (0.051,0.099) {$v_{4}$};
    \node[vertex,fill=green!25] (v5) at (-1.777,0.314) {$v_{5}$};
    \node[vertex,fill=orange!35] (v6) at (3.056,0.347) {$v_{6}$};
    \node[vertex,fill=green!25] (v7) at (2.899,2.683) {$v_{7}$};
    \node[vertex,fill=green!25] (v8) at (-1.971,-3.187) {$v_{8}$};
    \node[vertex,fill=cyan!25] (v9) at (-0.990,-1.660) {$v_{9}$};
    \node[vertex,fill=orange!35] (v10) at (0.545,1.899) {$v_{10}$};
    \node[vertex,fill=green!25] (v11) at (2.749,-2.460) {$v_{11}$};
    \node[vertex,fill=cyan!25] (v12) at (1.723,-1.022) {$v_{12}$};
    \node[vertex,fill=cyan!25] (v13) at (0.490,-3.031) {$v_{13}$};
    \draw[draw=red!80!black,line width=1.4pt] (v1)--(v2);
    \draw[draw=black!55,line width=0.62pt] (v1)--(v3);
    \draw[draw=black!55,line width=0.62pt] (v1)--(v4);
    \draw[draw=black!55,line width=0.62pt] (v1)--(v5);
    \draw[draw=black!55,line width=0.62pt] (v2)--(v3);
    \draw[draw=black!55,line width=0.62pt] (v2)--(v6);
    \draw[draw=black!55,line width=0.62pt] (v2)--(v7);
    \draw[draw=black!55,line width=0.62pt] (v3)--(v8);
    \draw[draw=black!55,line width=0.62pt] (v3)--(v9);
    \draw[draw=black!55,line width=0.62pt] (v4)--(v5);
    \draw[draw=black!55,line width=0.62pt] (v4)--(v11);
    \draw[draw=black!55,line width=0.62pt] (v4)--(v12);
    \draw[draw=black!55,line width=0.62pt] (v5)--(v10);
    \draw[draw=black!55,line width=0.62pt] (v5)--(v13);
    \draw[draw=black!55,line width=0.62pt] (v6)--(v7);
    \draw[draw=black!55,line width=0.62pt] (v6)--(v11);
    \draw[draw=black!55,line width=0.62pt] (v6)--(v13);
    \draw[draw=black!55,line width=0.62pt] (v7)--(v10);
    \draw[draw=black!55,line width=0.62pt] (v7)--(v12);
    \draw[draw=black!55,line width=0.62pt] (v8)--(v9);
    \draw[draw=black!55,line width=0.62pt] (v8)--(v12);
    \draw[draw=black!55,line width=0.62pt] (v8)--(v13);
    \draw[draw=black!55,line width=0.62pt] (v9)--(v10);
    \draw[draw=black!55,line width=0.62pt] (v9)--(v11);
  \end{tikzpicture}
  \caption{The exact orthogonality graph of the Yu--Oh thirteen-ray set. The three vertex colors correspond to the classical trit messages. The red edge $\{v_1,v_2\}$ is the unique monochromatic edge under the discussed encoding.}
  \label{fig:yuoh_classical_coloring}
\end{figure}

To clarify the operational role of the extension,
suppose Alice is restricted to communicating the
corresponding reduced states $\rho_v$, without
access to the auxiliary system or to their
coherent encodings. Since all these states
commute, the optimal discrimination probability
for the endpoints of an edge $\{u,v\}$ is
$[1+D(\rho_u,\rho_v)]/2$, where
$D(\rho_u,\rho_v)=\|\rho_u-\rho_v\|_1/2$. Among the twenty-four edges, nine connect
reduced states with trace distance $1$,
three connect identical reduced states,
and the remaining twelve connect states
with trace distance $1/3$. Consequently,
the optimal average success probability
using the specified reduced preparations is
\begin{equation}
W_{\mathrm{red}}
=\frac12\left[
1+\frac{9+12/3}{24}
\right]
=\frac{37}{48}.
\label{eq:extended_comm_reduced_bound}
\end{equation}
This value is also achievable by the classical
probabilistic model of Eq.~\eqref{eq:communication_reduced_states}.
Thus, the coherent extension improves the
success probability from $37/48$ to unity
relative to the fixed reduced-state encoding,
and exceeds the stronger benchmark $47/48$
obtained by allowing arbitrary classical
trit encodings. The construction therefore demonstrates that
classically simulable mixed preparations can
admit extended realizations supporting a
dimension-bounded communication advantage.

\section{Concluding Remarks}\label{sec:discussion}
In this work, we have generalised the conventional description of contextuality for pure-state to include
ensembles to mixed quantum preparations through their
higher-dimensional realizations. Motivated by the observation that mixed states and POVMs may arise either from subjective ignorance about the underlying pure preparations and sharp measurements or from restricted access to additional degrees of freedom, we have shown that the statistics of any finite prepare-and-measure scenario can be reproduced using pure states and projective measurements in an enlarged Hilbert space, while simultaneously preserving the pairwise orthogonality and nonorthogonality relations among the original preparations. We have established that contextuality may remain concealed in the additional degrees of freedom underlying quantum preparations and measurements, a phenomenon we refer to as extended contextuality. Furthermore, have established a general sufficient condition for the
extended contextuality, demonstrating that every pairwise
nonorthogonal ensemble of weakly antidistinguishable
quantum states admits a contextual extension. Thus,
the possibility of conclusively excluding quantum
preparations provides a direct route to establishing
contextuality in an enlarged Hilbert space.

An interesting consequence of our framework is that
extended contextuality can arise even when the original
preparation-and-measurement statistics admit a classical
description. In particular, we have constructed a family
of mutually commuting mixed-state ensembles whose
statistics are classically simulable for arbitrary POVMs,
while their extended realizations exhibit contextuality.
Moreover, these ensembles remain extended-contextual
even when their constituent states become arbitrarily
close to one another and to the maximally mixed state
as the dimension increases. Our result established the distinction between classical simulability of operational statistics from contextuality of extended compatible quantum realizations. Importantly, extended contextuality does not necessarily imply operational contextuality of the original ensemble, since the extension introduces additional projective
contexts and need not preserve all operational equivalences
among the original preparations. Furthermore, we demonstrate an operational application of extended contextuality through a one-way communication task, where classically simulable mixed-state preparations admit extended realizations exhibiting a quantum advantage over any classical model. 

We also established a connection between extended
contextuality and bipartite quantum nonlocality. We have
shown that full Bell nonlocality implies extended
contextuality of the corresponding steered preparations,
provided the selected states are pairwise nonorthogonal.
This connection has been illustrated explicitly through
a fully nonlocal scenario, where the steered
preparations are weakly antidistinguishable and generate
a contextuality contradiction in an implied projective
scenario. Interestingly, preparation contextuality has
previously been connected to quantum advantages in
state discrimination \cite{SchmidSpekkens2018,Mukherjee2022,Flatt1,Flatt_2026,minCon}.
Here, we establish a related connection between
state-based extended contextuality and antidistinguishability,
which concerns the conclusive exclusion of preparations
rather than their identification. These results provide
a further perspective on the relationship between
contextuality, quantum state exclusion, and nonlocal
quantum correlations.

We further demonstrate an operational application of extended contextuality through a one-way communication task, where an extended realization of classically simulable mixed-state preparations enables a quantum advantage over dimension-matched classical communication. In particular, the orthogonality structure of the extended scenario allows perfect quantum success, whereas the optimal classical strategy remains bounded below unity.

There are several questions that are remained open. First, while weak
antidistinguishability provides a sufficient condition
for extended contextuality of pairwise nonorthogonal
mixed-state ensembles, it would be interesting to
determine a condition that is also necessary. Another direction is
to characterize the minimum ancillary dimension and
the number of additional projective contexts required
to obtain a contextual extension. Furthermore, since
the present constructions rely on exact zero-probability
relations, investigating their robustness against noise
and experimental imperfections would be important.
Finally, identifying physically implementable extensions
that preserve relevant operational equivalences and
allow direct experimental access to the contextuality-
witnessing measurements may clarify the operational
significance of extended contextuality and its possible
applications in quantum information processing.

\section*{Acknowledgments}
S.M. acknowledges ANRF National Post-Doctoral Fellowship (NPDF) under File No. PDF/2025/000262, Government of India.

\section*{AI Usage Statement}
The central idea of this work was conceived by the authors, who also performed all the principal calculations and derivations. The large language model ChatGPT (GPT-6) was used to assist in checking the proofs, improving the visual presentation of the figures, and refining the language of the manuscript for greater clarity. The authors take full responsibility for the accuracy, integrity, and scientific content of the work.

\bibliography{ref}

\end{document}